\documentclass[twocolumn]{aastex63}
\usepackage{amsmath}
\usepackage{comment}

\usepackage{enumitem}

\usepackage{physics}
\usepackage{CJK}

\shorttitle{Magnetic Equilibria in Stellar Interiors}
\shortauthors{Tuna et al.}

\graphicspath{{./}}

\usepackage{bm}
\newcommand{\buoy}{\Theta}
\newcommand{\vaisala}{Brunt--V\"ais\"al\"a }
\newcommand{\brunt}{\mathcal{N}}
\newcommand{\lundquist}{{Lu}}
\newcommand{\Alfven}{Alfv\'en}

\begin{document}
\begin{CJK*}{UTF8}{gbsn}

\title{From dynamo to equilibrium:\\ The landscape of stable magnetic configurations locked in stellar interiors}

\author[0000-0002-2002-6860]{Semih Tuna}
\affil{Department of Physics and Columbia Astrophysics Laboratory, Columbia University, New York, NY 10027, USA}

\author[0000-0001-5287-498X]{Valentin A. Skoutnev}
\affil{Department of Physics and Columbia Astrophysics Laboratory, Columbia University, New York, NY 10027, USA}

\author[0000-0001-5660-3175]{Andrei M. Beloborodov}
\affil{Department of Physics and Columbia Astrophysics Laboratory, Columbia University, New York, NY 10027, USA}

\correspondingauthor{
Semih Tuna
\email{semih.tuna@columbia.edu}
}

\begin{abstract}

Magnetic fields locked in stably stratified stars originate from past dynamos, yet how dynamo-generated states relax into long-lived equilibria is poorly understood. Relaxation can be significantly constrained by magnetic helicity conservation and stable stratification,
which together motivate a core ``phase space'' of magnetic configurations. For non-rotating stars, it spans five dimensionless parameters that control the relaxation path and the final equilibrium. We demonstrate the role of each parameter with a large suite of full-ball relaxation simulations.
We find that magnetic energy of the equilibrium scales  linearly with the initial helicity fraction, with no evidence for non-helical equilibria. This scaling suggests that the variety of field strengths measured in red giant cores may reflect 
how helicity is deposited by their receding convective cores on the main sequence.
We also find that a strong radial component $B_r/B$ limits the ability of small-scale structures to grow in size during relaxation, which leads to complex equilibria. Finally, we present novel equilibria confined within a shell, including a predominantly toroidal configuration similar to fields found recently inside the main-sequence star KIC~9244992.

\end{abstract}


\section{Introduction}
\label{sec:introduction}

Magnetic fields can form stable configurations in stellar interiors following dynamo activity.
These fields are probed by spectroscopy when they emerge at stellar surfaces \citep{Ferrario+15, Wade+16} or by 
asteroseismology when they remain buried in deep interiors (see \citealt{Aerts21} for a review). 
They redistribute angular momentum in evolving stars
\citep{Mestel&Weiss87, 
Maeder&Meynet14,
Skoutnev&Beloborodov25}.
They also play an important role in the 
activity of compact remnants (e.g. \citealt{Thompson&Duncan96a, Scaringi+17}).
The structure of these long-lived configurations likely retains some memory of their dynamo origin. However, a predictive theory connecting dynamos to  stable equilibria is currently missing.

Historically, magnetic relaxation simulations have
proven to be an efficient method for constructing equilibria.
Braithwaite and collaborators pioneered this 
approach using random initial fields that dynamically evolve toward equilibrium, and demonstrated that massive star envelopes can support stable magnetic fields 
\citep{Braithwaite&Spruit04, Braithhwaite&Nordlund06}.
Their equilibria took the shape of twisted tori
\citep{Prendergast56} or possessed more complex spatial structure depending on the radial distribution of the initial fields \citep{Braithwaite08}. 
Subsequent numerical studies found that
stable background stratification is necessary
for 
the
stability of
the magnetic equilibrium 
\citep{Mithcell+15, Armaza+15, Becerra+22a}, in agreement
with theoretical considerations \citep{Reissenegger09}. 
Stability also requires some mixture of toroidal and poloidal components \citep{Braithwaite09, Akgun+13, Becerra+22b}, as purely
toroidal and poloidal fields are unstable \citep{Tayler73, Markey&Tayler73}. 
These results generally apply to  slowly rotating stars.

Fields supplied by dynamos, however, are not completely random.
For example, differential rotation 
in stellar mergers generates 
predominatly toroidal fields (e.g. \citealt{Schneider+19}), whereas 
convection tends to generate toroidal and poloidal fields of comparable strength (e.g. \citealt{Brun+05}). The characteristic length scales of the fields, and the tangling of their toroidal and poloidal components likewise depend on the dynamo mechanism and redistribution of magnetic helicity (\citealt{Kissin&Thompson15b}). 
Which properties of the generated fields determine the final equilibrium after relaxation remains an open question.

In this Letter, we propose that these properties are selected by constraints on magnetic relaxation.
Magnetic helicity conservation is known to be 
the primary constraint in isolated systems \citep{Taylor74}, such as deep 
stellar interiors \citep{Broderick&Narayan08}.
This constraint prevents helical fields from completely decaying and requires them to form large-scale
structures as they relax \citep{Frisch+75}.
Stable stratification provides another constraint.
It confines fields inside the star and limits relaxation channels by suppressing radial motions.

For slowly rotating stars, we show that the outcome of relaxation depends on five parameters of the initial conditions that encode these constraints
(Sec.~\ref{sec:theoretical_background}).
They determine a
core \emph{phase space} of magnetic field configurations.
We 
isolate
the role of each parameter by varying them independently in a large suite of relaxation simulations
(set up in Sec.~\ref{sec:numerical_method}).
The resulting mapping from initial states to
equilibria
is presented in Sec.~\ref{sec:results}. 
Implications of the results for the long-term magnetism of stars and their compact remnants are discussed in Sec.~\ref{sec:discussion_conclusion}.

\section{Constraints on magnetic relaxation}
\label{sec:theoretical_background}

We consider magnetic relaxation
inside a stably stratified sphere of radius R (which represents, e.g. a stellar core).
Small deviations from hydrostatic equilibrium are subsonic because 
magnetic energy density is typically small compared to thermal pressure \citep{Reissenegger09}.
The initially out-of-balance Lorentz forces drive motions, which can last many \Alfven~timescales, until the field settles into an equilibrium. Below, we formulate the constraints on relaxation, and identify the relevant parameters.

\subsection{Helicity constraint}
\label{sec:helicity_constraint}

Magnetic helicity in volume $\mathcal{V}$ is defined as
\begin{align}
    H = \int_\mathcal{V}\,dV\,\bm{A}\cdot\bm{B},
\end{align}
where $\bm{A}$ is the vector potential, and $\bm{B} = \curl{\bm A}$ is the magnetic field. In magnetically closed systems,\footnote{
A magnetically closed volume has no field lines crossing its boundary.
} helicity is an ideal invariant
\citep{Woltjer58}.
In magnetically open systems, where helicity can be exchanged across boundaries, a relative measure of helicity can be defined \citep{Berger&Field84}.
We focus below on magnetic fields in stably stratified zones that are sufficiently isolated from convective zones and the stellar surface so that helicity is an ideal invariant. Helicity remains important in non-ideal MHD because its resistive decay occurs on timescales much longer than the dynamical (\Alfven) timescale \citep{Berger84}. It therefore serves as an approximate invariant 
of dynamical evolution, constraining magnetic relaxation \citep{Taylor74}.

The helicity $H(k)$ of a magnetic structure with characteristic wavenumber $k$ and energy $E(k)$ satisfies $|H(k)| \leq 8\pi E(k)\,k^{-1}$
(e.g. \citealt{Frisch+75}). The
\emph{helicity fraction} of a field with energy and helicity spectra $E(k), H(k)$ can be defined as
\begin{align}
    s = \frac{|\sum_k\,H(k)|}{\sum_k\,8\pi E(k)\,k^{-1}},
    \label{eq:s_def}
\end{align}
where $k$ is the Fourier/Bessel wavenumber in Cartesian/spherical geometry (Appendix~\ref{app:spectral_decomposition}). Fields with $s = 1$ are called \emph{maximally helical}. 
Since helicity is nearly conserved ($s\,E\,k^{-1} \sim \rm constant$), decay of maximally helical fields requires a growth in the characteristic scale $k^{-1}$, i.e. inverse cascade of energy \citep{Frisch+75}. This is enabled by magnetic reconnection during turbulent relaxation \citep{Hosking&Schekochihin21}.
If the inverse cascade reaches the system size and helicity remains conserved, then relaxation is halted and any further evolution will occur resistively, on Ohmic timescales. Such configurations are therefore stable equilibria.
In a spherical domain, they take the shape of twisted tori \citep{Broderick&Narayan08}.\footnote{We note that the Prendergast field has been found to be unstable \cite{Kaufman+22}. Because the field is large scale and nearly maximally helical, we expect the instability to saturate with little energy loss as the field relaxes to a nearby stable equilibrium.}

A magnetic field in spherical geometry can be expressed in terms of its toroidal and poloidal scalars $T, P$ \citep{Chandrasekhar61}:
\begin{align}
    \bm{B} = \overbrace{\curl{(T \bm{r})}}^{\bm{B}_T} + \overbrace{\curl{(\curl{(P \bm{r})}})}^{\bm{B}_P}.
    \label{eq:tor_pol_decomposition}
\end{align}

This decomposition has a few important properties: 
\begin{enumerate}[label= (\roman*)]
    \item Toroidal fields live on spheres, $\bm{B}_T = (0, B_\theta, B_\phi)$, whereas
    poloidal fields are three-dimensional, 
    $\bm{B}_P = (B_r, B_\theta, B_\phi)$.  
    Only in axisymmetry, toroidal fields are
    purely azimuthal, $\bm{B}_T(r,\theta) = (0,0,B_\phi)$, and poloidal fields 
    are purely meridional, $\bm{B}_P(r,\theta) = (B_r, B_\theta,0)$. 
    We use the terms \emph{toroidal} and \emph{poloidal} in their full generality.
    \item A poloidal field 
    $\bm{B}_P = B_r\vu{r} + \bm{B}_\perp$ 
    with characteristic
    angular and Bessel
    wavenumbers $\ell/R$ and $k$ satisfies $B_r/B_P \sim \ell/(kR)$ due to $\nabla\cdot\bm{B}_P = 0$.\footnote{
    This is analogous to
    a Fourier mode $\bm{B}({\bm{k}})
    = B_z\vu{z} + \bm{B}_\perp$
    with wavevector $\bm{k} = k_z\vu{z} + \bm{k}_\perp$,
    for which $B_z/B \sim k_\perp/k$
    if $k_z \neq 0$.}
    \item $\bm{B}_T$ and $\bm{B}_P$ are orthogonal, so total magnetic energy $E$ is the sum $E = E_T + E_P$ of toroidal and poloidal energies $E_{T, P}$.
    \item Magnetic helicity scales as $H \propto B_T\,B_P \sim \sqrt{E_T\,E_P}$. 
\end{enumerate}

We characterize $\bm{B}_{T,P}$ by their energy spectra $E_{T, P}(\bm{k})$ 
\begin{align}
    E_{T, P} &= 
    \frac{1}{8\pi}\,
    \int\,dV\,B_{T,P}^2 = \sum_{\bm{k}}
    \,E_{T,P}(\bm{k}),
\end{align}
where $\bm{k}$ is the wavevector, and define the \emph{toroidal-poloidal coupling parameter}
\begin{align}
    s_{TP} &= \frac{|\sum_k\,H(k)|}{\sum_{\bm{k}}\,16\pi\sqrt{E_T(\bm{k})\,E_P(\bm{k})}\,k^{-1}},
    \label{eq:s_TP_def}
\end{align}
with $0 \leq s_{TP} \leq 1$ (see Appendix~\ref{app:spectral_decomposition} for details). 
While $s$ (Eq.~\ref{eq:s_def}) measures the fractional
helicity relative to the maximum
allowed for a fixed total energy spectrum, 
$s_{TP}$ measures the fractional helicity relative to the maximum allowed for separately fixed toroidal and poloidal energy spectra. This distinction becomes important
in stably stratified stellar interiors, because evolution of $E_P$ is restricted (see below). Hereafter, we use $s_{TP}$ as the main helicity parameter, and loosely call it ``helicity fraction.''

Helicity conservation then can be stated as
\begin{align}
    H \sim s_{TP}\,\sqrt{E_{ T}\,E_{ P}}\,k^{-1} \sim \rm const.
    \label{eq:helicity_constraint}
\end{align}
This relation suggests that a magnetic configuration with a given total magnetic energy can be characterized by three parameters:
$s_{TP}$, $E_T/E_P$, and $k$. 

\subsection{Stratification constraint}
\label{sec:stratification_constraint}

Radial perturbations in a stably stratified fluid are restored by
buoyancy at the \vaisala frequency $N$.
During magnetic relaxation, 
the Lorentz force drives fluid flows with a characteristic  \Alfven~speed $v_A=B/\sqrt{4\pi\rho}$ and frequency $\omega_A(k)\sim k v_A(k)$.
The dynamical importance of the buoyancy force at a given scale $k^{-1}$ depends on the ratio (e.g., \citealt{Skoutnev+21})
\begin{align}
    \mathcal{N}(k) \equiv \frac{N}{\omega_A(k)}
    = \frac{N}{k\,v_A(k)} .
    \label{eq:N_A_def}
\end{align}
A characteristic scale $k^{-1}$ can be defined using the energy spectrum (Sec.~\ref{sec:numerical_method}). We say that the relaxation is strongly stratified when $\brunt>1$ at this scale.
This condition is typically satisfied in stably stratified stellar interiors
\citep{Reissenegger09}. In this regime,
buoyancy can restore
radial displacements faster than the Lorentz force can drive them. An approximate radial force balance is thus maintained
while the horizontal motions 
remain unrestricted. Relaxation then occurs with $v_r\ll v$.

Note that $\brunt$ typically increases
during relaxation. 
For example, 
for
maximally helical
fields,
helicity conservation $H\sim E k^{-1}\approx {\rm const}$ implies 
$E\sim v_A^2\sim k$, 
and hence  $\brunt(t) \sim k(t)^{-3/2}$, where $k^{-1}(t)$
grows with time. 

It is instructive to set $v_r=0$ as
a toy model of strongly stratified evolution. For incompressible flow, $\nabla\cdot\bm{v} = 0$, appropriate for subsonic relaxation, the radial component of the ideal MHD induction equation becomes
\begin{align}
    (\partial_t + \bm{v}_{\perp}\cdot\nabla)\,B_r
    &
    =
    0 ,
    \label{eq:Br_advection}
\end{align}
where $\bm{v}_\perp$
is the horizontal velocity.
The radial field $B_r$ 
thus evolves only through horizontal advection,
which implies
\begin{equation}
    E_r = \frac{1}{8\pi}\int dV\,B_r^2
    = \rm const.
    \label{eq:Er_conservation}
\end{equation}
In particular, $E_r$ cannot be generated or used to drive motions. These constraints also hold at finite resistivity, because Ohmic dissipation cannot generate $E_r$,\footnote{For a magnetically closed volume, one can show that 
$dE_r/dt =  \eta\int\,dV\,B_r\,(\nabla^2\,\bm{B})_r \leq 0$, where $\eta$ is the magnetic diffusivity.}
or help channel $E_r$ to kinetic energy. 
For example, $B_r$ cannot reconnect because that would require radial motions. 

Because $E_r$ is the most constrained component of energy, it is natural to rewrite helicity conservation (Eq.~\ref{eq:helicity_constraint}) in terms of $E_r$.
Using $E_r \sim (\ell/kR)^2 E_P$ gives
\begin{align}
    H \sim s_{TP}\sqrt{E_r\,E_T}R\,\ell^{-1} \sim 
    \rm const.
    \label{eq:helicity_constraint_Er}
\end{align}
In particular, if $E_T \sim E - E_r$, neither $E_r$ nor $E_T$ can increase. For $s_{TP}\sim1$, helicity conservation
requires $\ell$ to decrease during relaxation (i.e. energy transfer to larger scales).

The transfer of $E_r$ to large scales must occur through horizontal advection of $B_r$. This requires special motions that
bring together fields with alike values of $B_r$.
However, the magnetic tension force 
from sufficiently strong radial fields
can suppress these horizontal motions.
This implies distinct outcomes for relaxation,
depending on $E_r/E$. When $E_r \ll E$,
tension due to $B_r$ is weak. The field can inverse cascade to the system size and still remain nearly horizontal $E_r \ll E$. Relaxation then terminates at a large-scale, predominantly horizontal equilibrium. When $E_r \sim E$, the tension is strong and motions are weak. As a result, the relaxation can terminate at a small-scale, predominantly poloidal equilibrium.

\begin{figure*}
    \centering
    \includegraphics[width=\textwidth]{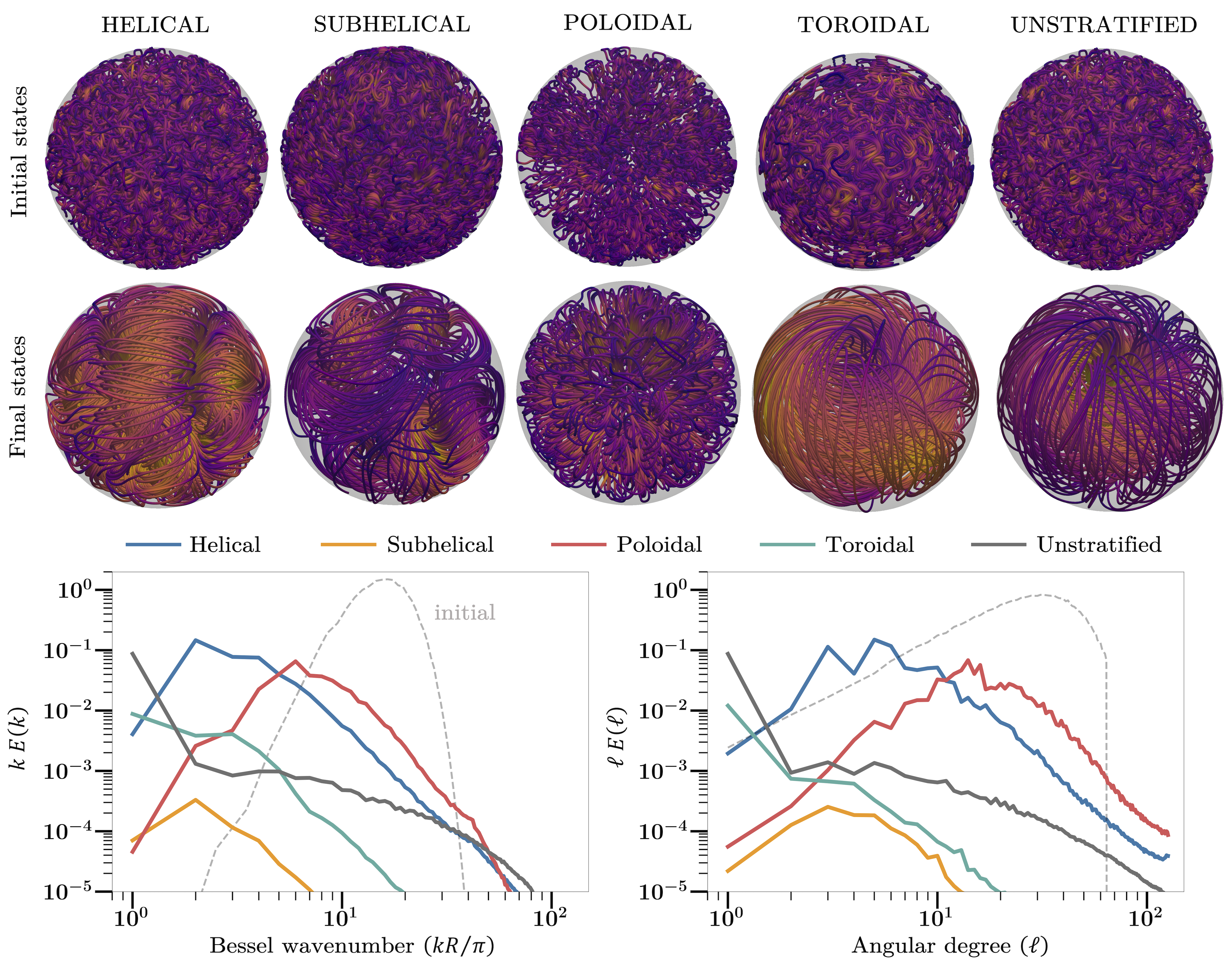}
    \caption{
    Representative magnetic field configurations across the landscape of stable magnetic equilibria confined in a stellar core of radius $R$.
    The initial out-of-equilibrium magnetic fields and their final equilibrium states are shown in the top and middle rows, respectively.
    The bottom row shows their Bessel and angular energy spectra, $E(k)$ and $E(\ell)$ (Eq.~\ref{eq:spectra_def}).  
    The simulations form part of a parameter survey (Table~\ref{tab:simulation_parameters})
    varying the stratification and magnetic field properties at fixed initial energy spectra (gray dashed lines). 
    \texttt{HELICAL} and \texttt{UNSTRATIFIED} isolate the effect of stable stratification by comparing the relaxation of maximally helical fields in stratified and unstratified backgrounds. \texttt{HELICAL} and \texttt{SUBHELICAL} isolate the effect of the initial helicity fraction, while \texttt{POLOIDAL} and \texttt{TOROIDAL} compare initially poloidal- and toroidal-dominated fields in a stratified star. Absent
    stratification, the field relaxes toward a large-scale twisted torus configuration confined
    by the perfectly conducting outer boundary. Stable stratification instead permits a broader family of equilibria that retain a systematic dependence on the initial field.
    }
    \label{fig:streamlines_landscape}
\end{figure*}

\subsection{
A phase space of magnetic configurations
}

In summary, the constraints of magnetic helicity conservation and stable stratification select the relaxation paths for an initial magnetic configuration. Magnetic helicity conservation 
depends on $E_T, E_P$, and $s_{TP}$,
while stratification 
depends on $\brunt$ and 
constrains the evolution of $E_r$.
We thus arrive at a core \emph{phase space} of magnetic configurations in stellar interiors:
\begin{align}
    \biggl(s_{TP}, 
    \frac{E_T}{E_P},
    kR,
    \frac{E_r}{E_P},
    \brunt\biggr).
    \label{eq:param_full_list}
\end{align}

\section{Computational Method for Magnetic Relaxation}
\label{sec:numerical_method}

\begin{figure*}
    \centering
    \includegraphics[width= \textwidth]{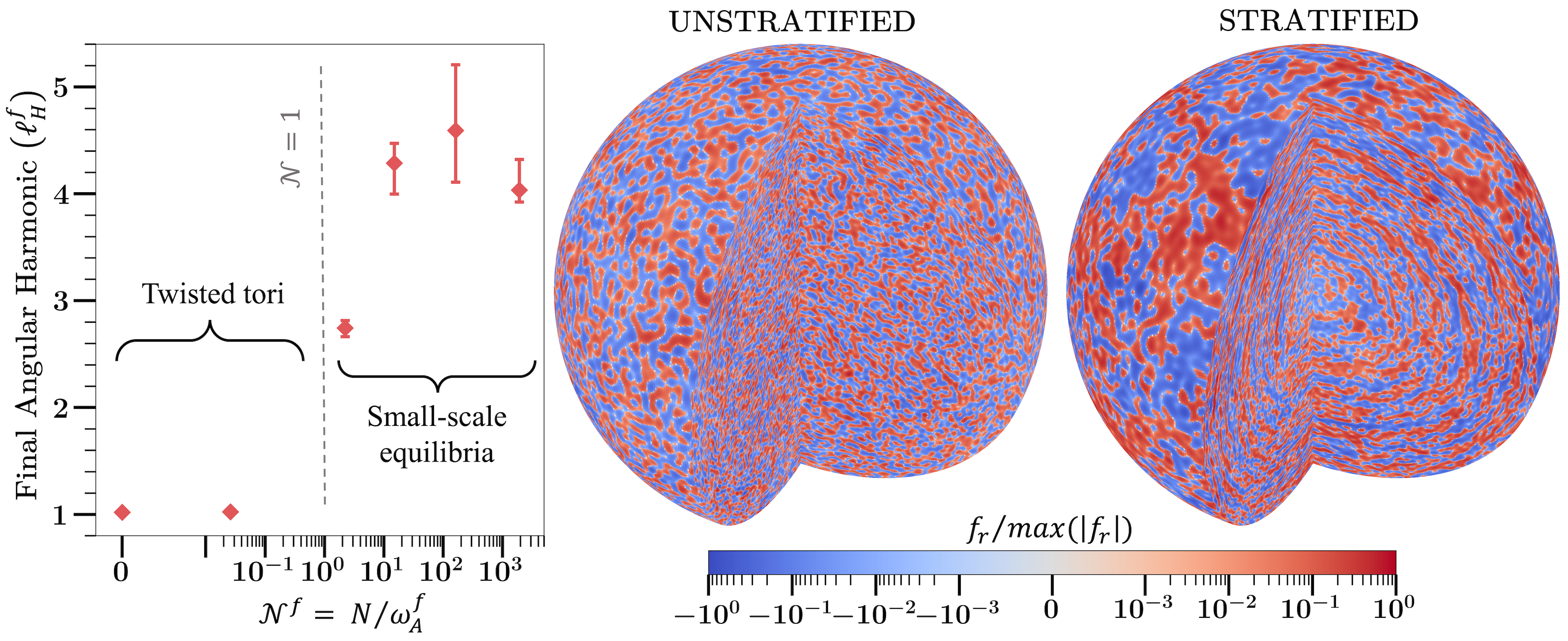}
    \caption{
    Stable stratification suppresses radial motions, allowing complex equilibria to form. Left: a parameter scan showing the final angular harmonic, $\ell_H^f$, as a function of the final stratification parameter, $\brunt^f$, for initially maximally helical fields ($s_{TP}^i \approx E^i_T/E^i_P \approx 1$) with $\ell_H^i\approx 18$. Right: Snapshots of the radial force density $f_r = f_r^{\rm buoyancy} + f_r^{\rm pressure} 
    + f_r^{\rm Lorentz}$ during 
    unstratified ($\brunt^i = 0$) 
    and stratified ($\brunt^i \approx 7$) relaxation.
    Stratified relaxation is characterized by horizontal, pancake-like structures  similar to those in hydrodynamic stratified turbulence \citep{Davidson13}. This limits magnetic field rearrangement and 
    can halt the inverse cascade before fields reach the domain scale, resulting in small-scale equilibria.
    }
    \label{fig:brunt_scan}
\end{figure*}

We now explore the parameter space introduced in Sec.~\ref{sec:theoretical_background} using direct numerical simulations of magnetic relaxation in a stably stratified stellar core.
The core is modeled as a ball of radius R with a perfectly conducting surface.
We use
\texttt{Dedalus} \citep{Burns+20} to solve the equations of Boussinesq MHD in the full ball, as appropriate for subsonic relaxation
\citep{Spiegel&Weiss82, Lecoanet26}.
The equations and boundary conditions are 
stated
in Appendix~\ref{app:equations_bdry_conditions}. 
Here, we summarize  
the initialization procedure 
and 
diagnostics; their detailed description is given
in Appendices~\ref{app:spectral_decomposition},
~\ref{app:initial_conditions}.

 We represent fields in the eigenbasis of a curl operator \citep{Chandrasekhar&Kendall57}. This is a complete basis for the space of fields satisfying perfectly conducting boundary conditions \citep{Yoshida&Giga90}; it is most convenient for simultaneously controlling the energy and the helicity spectrum. The eigenmodes are labeled by 
 integer tuples $(\ell,m,n)$, where $(\ell,m)$ label spherical harmonics, and $n$ labels the radial wavenumber at given $\ell$. Each mode is characterized by a wavenumber $k_{\ell n}$ determined by the boundary conditions. Total magnetic energy is the sum of individual mode energies $E_{\ell mn}$. We define the \emph{Bessel spectrum} $E(k)$ and angular spectrum $E(\ell)$ of magnetic energy as
\begin{align}
    E(k) = \sum_{
    k_{\ell n} \in \mathcal{I}_k}
    \,E_{\ell mn},
    \quad
    E(\ell) = \sum_{m,n}\,E_{\ell mn}  \label{eq:spectra_def},
\end{align}
where $\mathcal{I}_k$ 
is the bin of width $\Delta k = \pi/R$ centered 
at $k$.
We define the characteristic Bessel wavenumber and angular harmonic as
\begin{align}
    k_H &= \frac{\sum_{\ell mn}\,E_{\ell mn}}{\sum_{\ell mn}\,k_{\ell n}^{-1}\,E_{\ell mn}},
    \quad
    \ell_H = \frac{\sum_{\ell mn}E_{\ell mn}}
    {\sum_{\ell mn}\,\ell^{-1}E_{\ell nm}},
    \label{eq:l_H_def}
\end{align}
where $k_H^{-1}$ and $R/\ell_H$ are the  characteristic scales;
in particular, 
$H = 8\pi E\,k_H^{-1}$
for a maximally helical field. 
The effective Lundquist number $\lundquist$ and the stratification parameter $\brunt$ 
(Eq.~\ref{eq:N_A_def}) are defined as
\begin{align}
    \lundquist = \frac{v_{A}} {\eta\,k_H},
    \quad
    \brunt = \frac{N}{k_H\,v_{A}},
    \qquad
    \label{eq:lundqusit_N_A_def}
\end{align}
where 
$v_{A}^2 = \langle B^2/(4\pi\rho_0) \rangle_V$ is the root-mean-square \Alfven~velocity,
$\eta$ is the magnetic diffusivity, and $\langle.\rangle_V$ denotes volume average.

For each simulation,
we choose
the initial parameters 
$\brunt^i, s^i_{TP}, E_T^i/E^i_P, 
\ell_H^i/(k_H^iR), k_H^iR, \lundquist^i$, 
with $\ell_H^i/(k_H^iR)$
determining 
$E_r^i/E_P^i$ (see Appendices \ref{app:initial_conditions} and \ref{app:further_scans}).
We impose an initial energy spectrum $E(k)$ that peaks at $k_H^i$, whose analytical form is the same in all simulations. Magnetic helicity is controlled by setting $s^i_{TP}$ and $E^i_T/E^i_P$ for each mode. The phases of the modes are otherwise drawn randomly. 
Stratification and the Lundquist number are determined 
by the
\vaisala frequency $N$
and the magnetic diffusivity $\eta$. We set the kinematic viscosity and buoyancy diffusivity equal to the magnetic diffusivity $(\eta = \nu = \kappa)$.
\footnote{
This diffusivity ordering is representative of compositionally stratified regions of stars. In thermally stratified regions, the dominant thermal diffusivity ($\kappa\gg\nu,\eta$) will primarily modify the secular evolution of the equilibrium after relaxation.
}
The initial velocity field and the buoyancy field are set to zero.

 Determining when 
 a relaxation simulation
 reaches an equilibrium
 is non-trivial
 because
 the system continues to slowly evolve 
 due to finite diffusion,
 effects,
 even after the field has largely relaxed.
 A magnetic configuration is deemed to reach an equilibrium 
 when the instantaneous decay timescales of magnetic energy $t_E = E/|\dot{E}|$ and helicity $t_H = H/|\dot{H}|$
 become comparable
 (see Appendix~\ref{app:simulation_suite}). The 
 subsequent decay proceeds
 on Ohmic timescales.

\section{Relaxed Magnetic Configurations}
\label{sec:results}

\subsection{Magnetic equilibria in the full ball}
\label{sec:cores}

We now present a series of magnetic equilibria that can describe fields trapped in stellar cores. The simulations explore the dependence of the final equilibrium on the parameters in Eq.~(\ref{eq:param_full_list});
the full simulation suite is summarized in Table~\ref{tab:simulation_parameters}. Fig.~\ref{fig:streamlines_landscape} 
shows five
representative equilibria from the parameter scans of 
$\brunt$, $s_{TP}$, and  $E_T/E_P$.
Each scan varies one parameter at a time,
starting from the reference simulation \texttt{HELICAL}. 
This simulation is initialized 
with strong stratification and small-scale, isotropic, helical fields: $\brunt^i \approx 7$, $k^i_H \approx 13\pi/R$, $s^i_{TP} \approx E^i_T/E^i_P \approx 1$, and $E^i_r \approx E^i/3$.

We first examine the role of stable stratification by varying $\brunt^i \in [0, 10^2]$. Fig.~\ref{fig:brunt_scan} shows the final angular harmonic of the equilibrium, $\ell_H^f$, as a function of the final stratification parameter $\brunt^f\in [0, 10^3]$
. 
A clear transition occurs around $\brunt^f\sim1$. For $\brunt^f<1$, stratification remains dynamically negligible
during relaxation, allowing an
unimpeded inverse cascade 
to the domain scale.\footnote{
For vacuum boundary conditions at $r=R$ (e.g. appropriate for a stellar surface), such equilibria cannot form because toroidal fields cannot be supported near the surface.
}
The fields then form large-scale twisted tori with $\ell_H^f=1$, as exemplified by \texttt{UNSTRATIFIED} in Fig.~\ref{fig:streamlines_landscape}. For $\brunt^f>1$, stratification is
significant during the evolution (even if initially $\brunt^i<1$), and arrests the inverse cascade at intermediate scales. The resulting
configurations
are more complex, and have $\ell_H^f\sim4$,
as illustrated by \texttt{HELICAL}. We also varied $k_H^i\,R$, and found that it weakly affected 
$\ell_H^f$ (Table~\ref{tab:simulation_parameters}).

\begin{figure*}
    \centering
    \includegraphics[width= \textwidth]{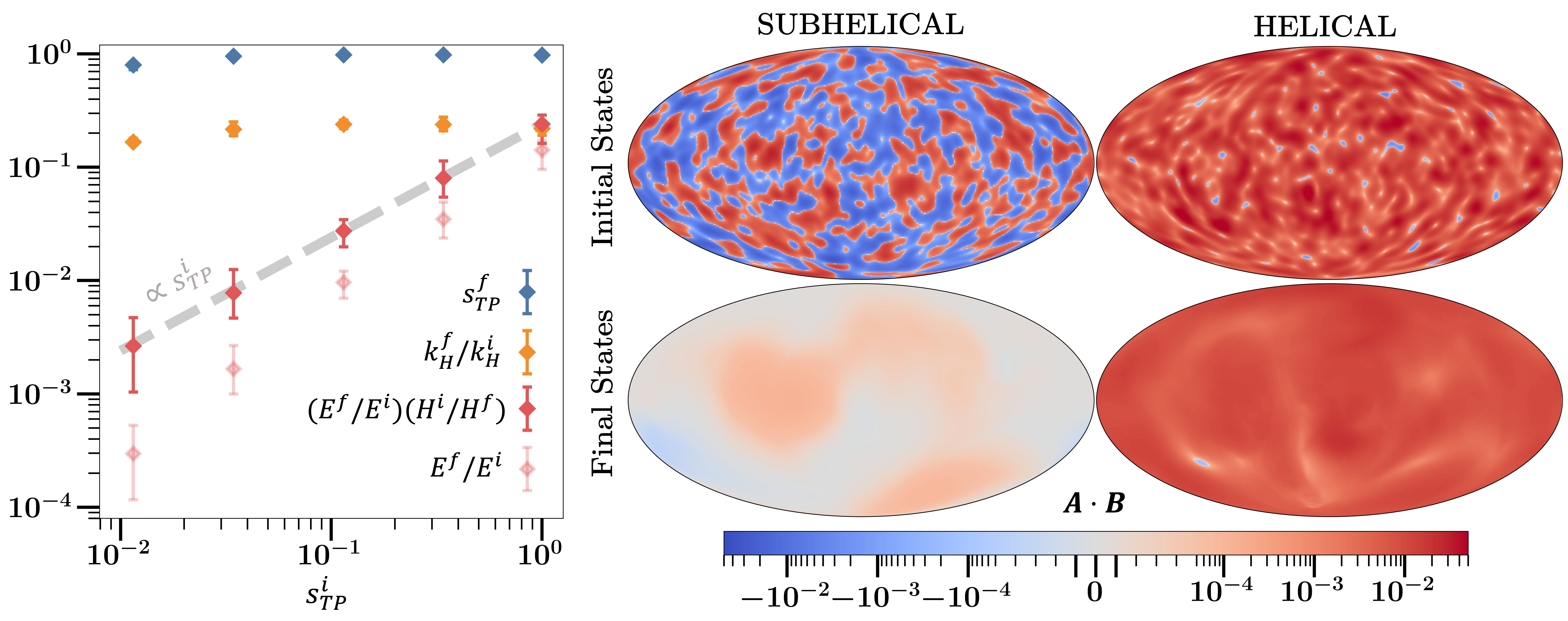}
     \caption{
    Subhelical fields $(s^i_{TP} < 1)$  settle into helical equilibria $(s^f_{TP} \approx 1)$
    after substantial 
    energy decay, 
    even in a stably stratified star.
    Left: Parameter scan (Table~\ref{tab:simulation_parameters}) of the initial helicity fraction, $s_{TP}^i$,
    for fields with $E_T^i/E_P^i\simeq1$ in a stably stratified star with $\brunt^i\approx7$.
    The results suggest that stratification alone is not sufficient  for initially non-helical fields ($s^i_{ TP}=0$) to find an equilibrium state (see text).
    Right: Mollweide projections of the helicity density, $\bm{A}\cdot\bm{B}$, evaluated at $r/R=0.5$ for \texttt{SUBHELICAL} ($s_{TP}^i=0.01$) and \texttt{HELICAL} ($s_{TP}^i=1$). During stratified, subhelical relaxation, opposite-sign helicity patches annihilate through horizontal motions, driving the helicity fraction towards its maximum ($s_{TP}^f\sim1$). 
    }
    \label{fig:s_TP_scan}
\end{figure*}

Next, we vary $s^i_{TP}$
to investigate how initial helicity affects the final equilibrium state. In subhelical simulations ($s^i_{TP} < 1$), helicity density $\bm{A}\cdot\bm{B}$ initially changes sign throughout the volume, while 
the maximally helical simulation ($s^i_{TP} = 1$) has a fixed helicity sign (Fig.~\ref{fig:s_TP_scan}, right panel). Absent stratification, magnetic structures with opposite helicity sign tend to annihilate \citep{Hosking&Schekochihin21}. In particular, non-helical fields ($s^i_{TP} = 0$) typically decay rather than reaching an equilibrium. It has been an open question whether stable stratification can stabilize non-helical fields \citep{Braithwaite08} by preventing this annihilation process. We find that it generally does not: the final snapshot of \texttt{SUBHELICAL} indicates little variation in the helicity sign $(s^f_{TP} \approx 1)$, and much lower helicity density compared to \texttt{HELICAL},
suggesting that only the fraction of 
energy carrying the excess helicity survives.

The left panel of Fig.~\ref{fig:s_TP_scan} quantifies this observation. All final states have 
maximal toroidal-poloidal coupling, $s^f_{TP} \approx 1$ (blue), and similar characteristic scales $k^fR\,\approx 2-3$ (orange), while final energy decreases strongly with decreasing initial helicity fraction (faint red). 
This can be understood from the total helicity $H$ given in Eq.~(\ref{eq:helicity_constraint}).
Taking $s^f_{TP} \approx 1$, and fixed $k^f/k^i$ 
and $E^i_T/E^i_P \approx E^f_T/E^f_P$, 
one finds that
$(E^f/E^i)\, \propto (H^f/H^i)\,s^i_{TP}$, consistent
with the dark red data points. 
Helicity decay $H^f/H^i$ is 
non-negligible at the Lundquist numbers $Lu={\cal O}(10^3)$ attainable in simulations (Table~\ref{tab:simulation_parameters}).\footnote{Since 
$Lu$ drops significantly in subhelical simulations,
we restricted simulations
to $s^i_{TP} \geq 0.01$ for which 
we found $\lundquist^f \gtrsim 10^2$.
}
In stellar interiors with typical $\lundquist={\cal O}(10^{10})$ (e.g. \citealt{ji2011phase}), $H^f/H^i \approx 1$, which implies a linear scaling
\begin{align}
\label{eq:linear_scaling}
    E^f/E^i \propto s^i_{TP}.    
\end{align}
These results suggest that $E^f=0$ for $s^i_{TP}=0$. 
We note that Eq.~(\ref{eq:linear_scaling}) could break in special cases, e.g.
when opposite helicity structures reside in disconnected, stratified shells and cannot annihilate.

\begin{figure*}
    \centering
    \includegraphics[width= \textwidth]{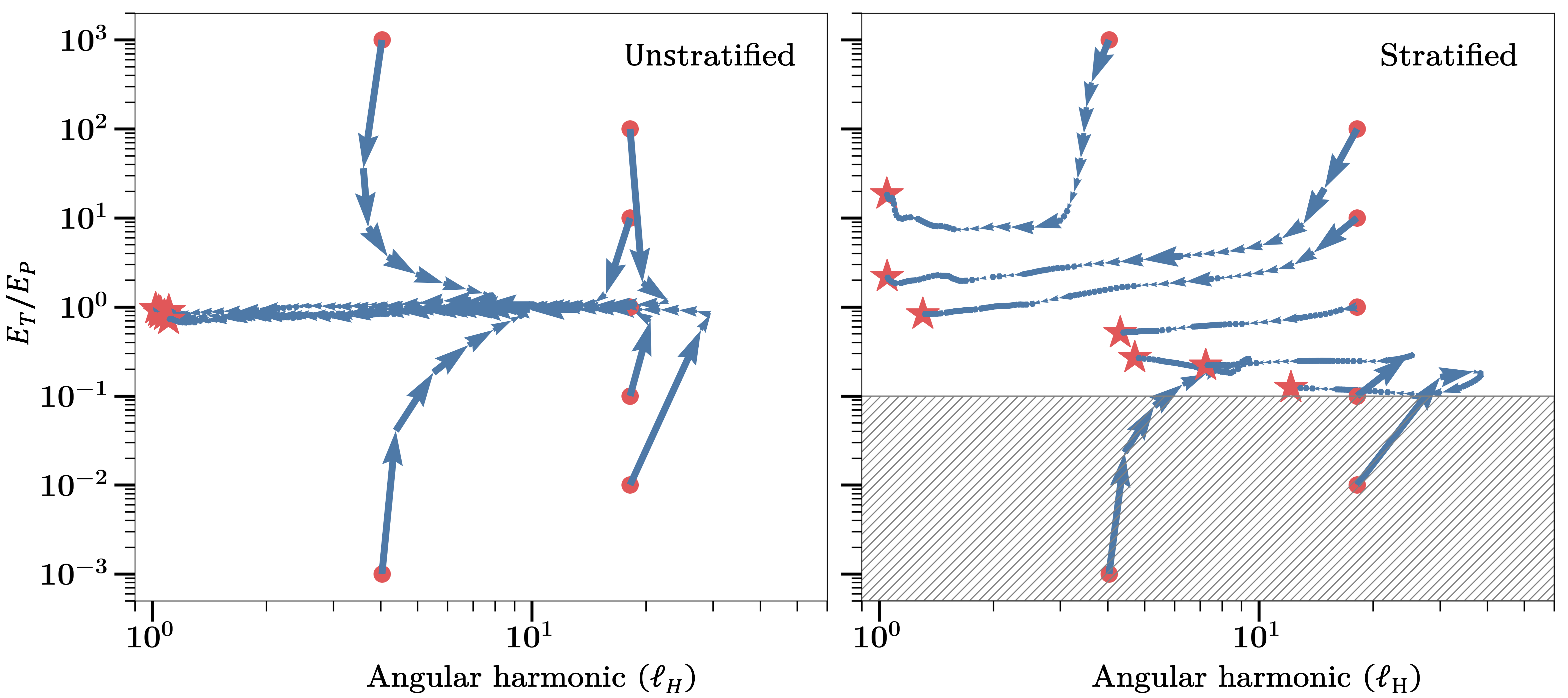}
    \caption{Dependence of equilibria on the initial toroidal-poloidal energy ratio.
    Trajectories in
    the $E_T/E_P-\ell_H$ plane
    are compared for stratified ($\brunt^i \approx 7$) and unstratified ($\brunt^i = 0$) simulations:
    red dots mark initial states, stars mark final states, and arrows indicate time evolution. Absent stratification, all initial states evolve to a twisted torus state with $\ell_H=1$ and $E_T/E_P\approx1$. With strong stratification, the final equilibrium depends on the initial $E_T/E_P$.
    Highly poloidal fields tend to form small-scale equilibria due to the constrained evolution of $E_r \sim E_P$. Highly toroidal fields tend to form large scale, predominantly toroidal equilibria. Hatched area $E_T/E_P \lesssim 0.1$ marks the unstable region found in previous works (e.g. \citealt{Braithwaite09}).
    }
    \label{fig:pol_tor_scan}
\end{figure*}

We now focus on the role of the toroidal-poloidal ratio $E_T/E_P$. Fig.~\ref{fig:pol_tor_scan} shows the relaxation paths in the $E_T/E_P -\ell_H$ plane, comparing relaxation with ($\brunt^i \approx 7$) and without ($\brunt^i=0$) stratification. 
Without stratification, all initial states evolve to twisted tori with
$\ell_H^f = 1$ and $E^f_T/E^f_P \approx 1$. 
With strong stratification, most of these initial states cannot reach the twisted torus state.
Instead, their relaxation terminates 
at stable equilibria with a range of
characteristic angular harmonics 
$1 \lesssim \ell_H^f \lesssim 12$ and toroidal-poloidal ratios $0.1 \lesssim E^f_T/E^f_P \lesssim 20$. Larger $E^f_T/E^f_P$ can be obtained with larger $\brunt^f$ for large enough $E^i_T/E^i_P$, but not exceeding the Tayler instability threshold \citep{Braithwaite09, Becerra+22b}.

Predominantly radial $(E_r \sim E)$ and predominantly horizontal $(E_r \ll E)$
fields follow distinct relaxation paths, as discussed in Sec.~\ref{sec:stratification_constraint}. Our model with largest $E_r^i/E^i \approx 0.65$ (Table~\ref{tab:simulation_parameters}) relaxes in two phases. 
First, toroidal energy $E_T$ is generated from the energy available for motions $E_P - E_r$.  In this phase, $E_r$ changes slowly and energy is transferred to higher angular harmonics $\ell_H \approx 30$ (Fig.~\ref{fig:pol_tor_scan}) consistent with Eq.~\ref{eq:helicity_constraint_Er}.
Once $E_T \sim (E_P - E_r)$, 
$E_T$ can no longer increase, so any further relaxation requires energy transfer to lower angular harmonics, as dictated by Eq.~\ref{eq:helicity_constraint_Er}.
This second phase of relaxation terminates at a small-scale equilibrium with $\ell_H^f \approx 12$ and a strong radial component $E^f_r/E^f \approx 0.8$.
Horizontal advection of $B_r$ (Eq.~\ref{eq:Br_advection}) appears 
to be insufficient for enabling the inverse cascade of the dominant energy $E_r$.

In contrast, predominantly horizontal fields efficiently inverse cascade and form large-scale tori with $\ell_H^f \approx 1$. Fig.~\ref{fig:pol_tor_scan} shows
cases of highly toroidal horizontal fields $E_T/E_P\gg1$.
Poloidal fields can also be predominantly horizontal, e.g. if they are non-axisymmetric and wound up by differential rotation. Such fields have significant radial structure, $\ell/(kR) \ll 1$.
In a separate scan (Appendix~\ref{app:further_scans}), we find that they also form large-scale tori.

\begin{figure*}
    \centering
    \includegraphics[width= \linewidth]
    {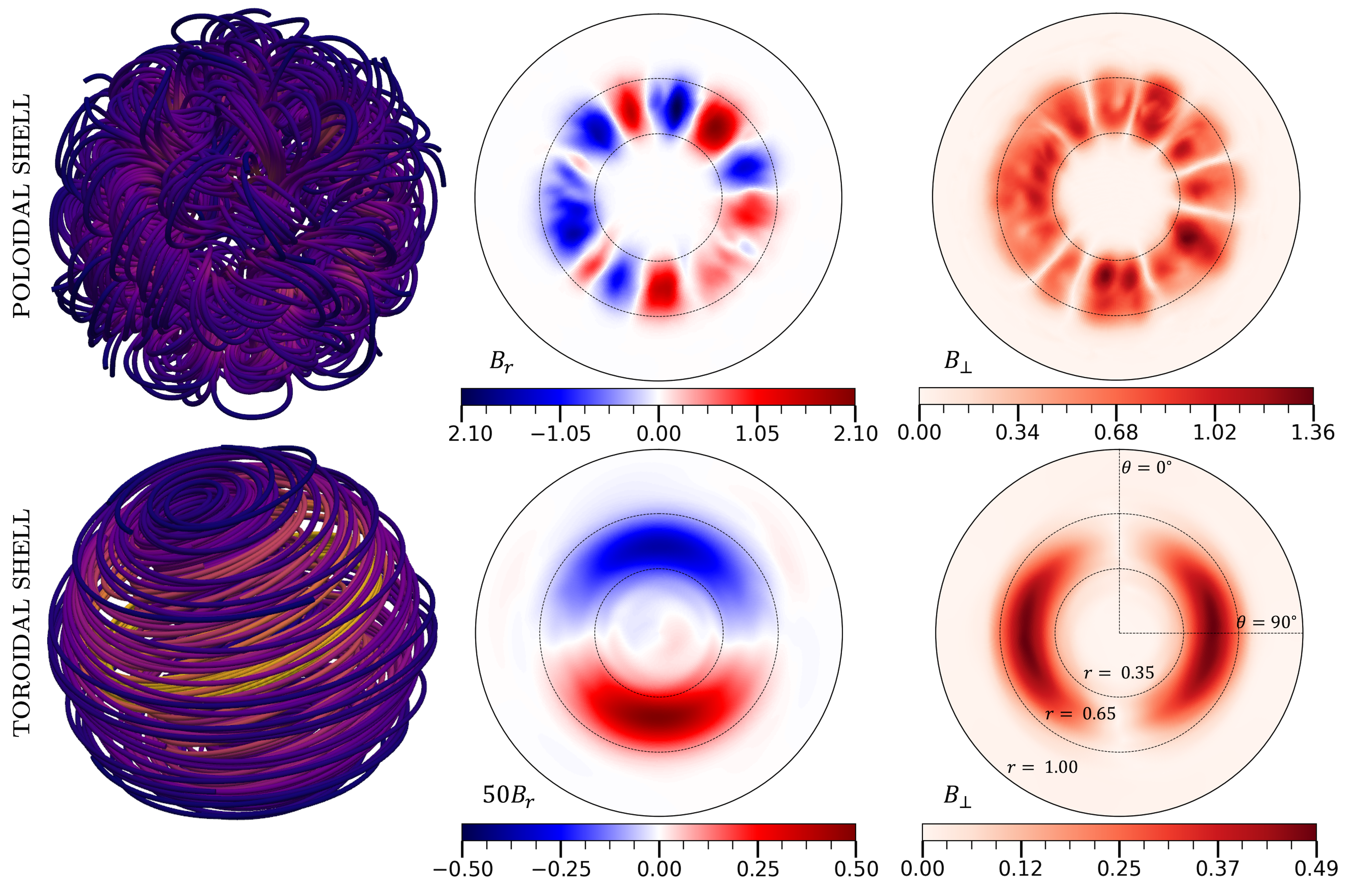}
    \caption{
    Example magnetic equilibria 
    localized
    in a stably stratified shell.
    These equilibria are relaxed from initial fields concentrated at 
    $0.35\lesssim r/R\lesssim0.65$
    (Appendix~\ref{app:initial_conditions})
    and remain localized because of the
    stratification. 
    The top row
    shows a poloidal-dominated equilibrium 
    with $B_r \approx 2\,B_\perp$ and angular harmonic $\ell_H^f \approx 7$.
    The bottom row
    shows a toroidal-dominated equilibrium
    with $B_\perp\approx 50B_r$ and $\ell_H^f \approx 1$.
    From left to right, columns show
    magnetic field lines,
    $\phi = \rm const$ slices of $B_r$, and the horizontal field strength $B_\perp = \sqrt{B_\theta^2 + B_\phi^2}$,
    where $B_r$ and $B_\perp$ are both
    in simulation units (Appendix~\ref{app:equations_bdry_conditions}). 
    }
    \label{fig:shell}
\end{figure*}

\subsection{Magnetic equilibria in shells}
\label{sec:shells}

Receding core convection zones in evolving stars may leave behind magnetic fields that relax within the compositionally stratified shell surrounding them.\footnote{Extinguished convective shells in massive stars may also leave behind shell equilibria.}
In a shell with outer radius $R$ and width $\Delta R < R$, inverse cascade is interrupted when the radial scale of the fields becomes comparable to $\Delta R$. 
Stable equilibria could then form with small-scale structure $k_H^{-1}\sim\Delta R < R$. As the convective core shrinks, the fields may pass through a continuous sequence of quasi-equilibria in shells of growing width, ending with a ball-filling equilibrium once the convection ceases.

To examine the landscape of shellular equilibria, we localized initial fields to $0.35 \lesssim r/R \lesssim 0.65$ and repeated our scans of $\brunt$, $s_{TP}$, and  $E_T/E_P$. The trends are similar to those of the ball-filling fields, except that the inverse cascade can halt at the shell-width scale $\Delta R$ for initially small-scale, maximally helical fields. The top row
in Fig.~\ref{fig:shell} shows such an equilibrium with $k_H^f\Delta R/\pi\sim1.5$. It is a poloidal-dominated equilibrium ($E^f_T/E^f_P \approx 0.3$) and has finer structure than its counterpart in the ball (e.g. $\ell_H^f \sim7$ in the shell versus $\ell_H^f \sim 4$ in \texttt{HELICAL}). By contrast, initially toroidally dominated fields relax to predominantly toroidal equilibria with large scale structure, as represented by the equilibrium in the bottom 
row of Fig.~\ref{fig:shell} with $k_H^fR/\pi\sim 2$, $\ell_H^f\sim1$. This equilibrium has $B_\phi \sim 50\,B_r$ at its center, 
similar to the asteroseismic inference of strong toroidal fields outside the receding convective core of main-sequence star KIC~9244992 \citep{Takata+26}.

\section{Discussion}
\label{sec:discussion_conclusion}

We have investigated the landscape of stable magnetic equilibria in non-rotating stellar interiors through a systematic approach to magnetic relaxation;
representative equilibria are shown in Fig.~\ref{fig:streamlines_landscape}.
Our results can be summarized as follows:

\begin{enumerate}[label= (\roman*)]
    
    \item Stable stratification is necessary to confine the field inside the star, absent other confining mechanisms. Stable equilibria exist for $\brunt \gtrsim 1$ (Fig.~\ref{fig:brunt_scan})
    
    \item The magnetic energy of the equilibrium scales linearly with the initial helicity fraction (Eq.~(\ref{eq:linear_scaling}), Fig.~\ref{fig:s_TP_scan}).
     This implies that non-helical fields typically decay, even with the constraint of stable stratification.
    
    \item 
    The radial field $B_r$ 
    (parameterized by $E_r/E$)
    has strong influence on the relaxation process and the resulting equilibria. Fields with a weak radial component typically relax to large-scale equilibria,
    while strong radial fields
    limit the ability of small-scale magnetic structures to inverse cascade, leading to small-scale equilibria (Fig.~\ref{fig:pol_tor_scan}).
    
\end{enumerate}
These results also hold in shell geometry. 
Fig.~\ref{fig:shell} shows
examples of shell equilibria,  
including a predominately toroidal configuration with
$B_{\phi} \approx 50\,B_r$. Such fields can exist outside convective zone boundaries, similar to the fields inferred in KIC~9244992 \citep{Takata+26}.

Our results offer a framework for predicting the long-term structure of magnetic equilibria left behind by extinguished stellar dynamos.
Simulations of convective-core dynamos in massive stars typically find complex fields with comparable toroidal and poloidal strengths (see \citealt{Kapyla+23} for a review), while differential rotation near convective boundaries can generate strong toroidal fields \citep{Guerrero+16, Ratnasingam+24}. The former may relax toward mixed toroidal/poloidal
equilibria similar to our models \texttt{SUBHELICAL} or \texttt{HELICAL}, whereas the latter may remain predominantly toroidal and large-scale, as in \texttt{TOROIDAL} (Fig.~\ref{fig:streamlines_landscape}). Similar toroidal-dominated states can be inferred from
simulations of proto-neutron-star dynamos \citep{Raynaud+20, Reboul-Salze+22} and stellar mergers (e.g. \citealt{Schneider+19}). 
Conversely, poloidal-dominated fields can arise in regions where a toroidal component cannot be supported, such as stellar surfaces. 
Magnetic equilibria diffusing outward lose their toroidal components near the surface, and may evolve through a sequence of increasingly poloidal-dominated equilibria \citep{Braithwaite08}, whose structure may resemble \texttt{POLOIDAL} in Fig.~\ref{fig:streamlines_landscape}.

Our simulations support that non-zero helicity remains crucial for survival of magnetic equilibria in stably stratified stars. The net helicity inherited from a dynamo depends on how helicity is redistributed
while the dynamo is active \citep{Blackman&Field01, Vishniac&Shapovalov14, Kissin&Thompson15b}.
Our parameter $s_{TP}$ quantifies the efficiency
of the dynamo in generating net helicity, given toroidal/poloidal field strengths and a length scale characteristic to the dynamo process. 
The fields deposited by receding convection dynamo in main-sequence stars may have stochastic values of $s_{TP}$. This can contribute to the variety of field strengths asteroseismically measured in red giant cores
\citep{Stello+16, Li+23,deheuvels2023strong}.

Our work can be extended in three ways:
(i) Magnetic equilibria spanning multiple hydrostatic scale-heights can be better modeled with an anelastic treatment instead of the Boussinesq approximation. However, we do not expect significant differences from our main results.
(ii) Boundary conditions can be modified to examine open configurations, which would be more representative of magnetic fields at the stellar surface. For example, configurations connected to an exterior potential-field are open and more prone to decay \citep{Braithwaite08, Mithcell+15}.
(iii) The phase space of magnetic configurations can be extended to rotating stars. Rotation generally helps stabilize magnetic fields whenever the rotation period is shorter than the \Alfven~timescale, as happens in many stars (e.g. \citealt{Braithwaite&Cantiello13}).

\noindent\emph{Use of AI.} The first author used ChatGPT (Sol 5.6) to help develop the spectral analysis library used to compute the magnetic field diagnostics reported in this work.

\noindent\emph{Data availability.} The simulation data supporting the results of this study are available from the corresponding author upon reasonable request.

\acknowledgements

We thank Luca Comisso, Alisa Galishnikova, Daniel Lecoanet, Yuri Levin, Brian Metzger, Lorenzo Sironi, Calum Skene, Steve Tobias, and Geoff Vasil for helpful discussions.
This work is supported by NSF grant AST-2408199.
A.M.B. is also supported by NASA grants 21-ATP21-0056 and 80NSSC24K1229, and Simons Foundation
grant 446228. This work was facilitated by MPPC grant
PHY-2206609.

\newpage
 
\appendix

\section{Model Equations and boundary conditions}
\label{app:equations_bdry_conditions}

We model magnetohydrodynamic evolution in a stably stratified stellar core under the Boussinesq approximation. 
The background hydrostatic state enters the model through the radial profiles of the \vaisala frequency $N(r)$ and the gravitational acceleration $g(r)$,
whose expansions near the center of the star are
\begin{align}
    N(r) = N_0\tilde{r} + 
    O(\tilde{r}^2),
    \quad
    g(r) = g_0\tilde{r} + 
    O(\tilde{r}^2),
    \quad \tilde{r} = r/R_\star,
\end{align}
where $R_\star$ is the stellar radius and
the constants
$N_0$ and $g_0$ are determined by the background stellar structure. Employing the vector potential formulation in the Coulomb gauge, the 
governing equations in cgs units 
read
\begin{align}
    \left(
    \partial_t\, + 
    \bm{v}\cdot\nabla
    \right)
    \,\bm{v} &= 
    -\frac{1}{\rho_c} \nabla P 
    + 
    \frac{1}{c\rho_c}\bm{J} \times \bm{B} 
    +
   \frac{1}{R_\star}    
    \buoy\bm{r} + 
    \nu\nabla^2\bm{v},\nonumber\\
    \left(\partial_t\, + \bm{v}\cdot\nabla
    \right)\,\buoy &= 
   -
   \frac{N_0^2}{\,R_\star}
   \,\bm{v}\cdot\bm{r}
   + \kappa\nabla^2\buoy,\nonumber\\
   \partial_t\bm{A} &= \bm{v}\times\bm{B} 
   - \nabla\Phi + \eta\nabla^2\bm{A},\nonumber\\
   \bm{B} &= \curl{\bm{A}},
   \quad
   \bm{J} = \frac{c}{4\pi}
   \curl {\bm{B}},\nonumber\\
   \nabla\cdot\bm{v} &= 
   \nabla\cdot\bm{A} = 0
   \label{eq:boussinesq_equations}.
\end{align}
Here $\rho_c$ is the (constant) central density of the star; $\buoy = -g_0\rho/\rho_c$ is the buoyancy 
acceleration due to the density perturbations $\rho$; $\bm{v}$ is the velocity field; $P$ is a modified pressure variable; $\bm{B}, \bm{A},$ and $\Phi$ are  the magnetic field, the vector potential, and the gauge scalar; $\nu,\eta,$ and $\kappa$ are the kinematic viscosity, magnetic diffusivity, and buoyancy diffusivity; and $c$ is the speed of light. We refer the reader to Sec. 4 of \citealt{Barker&Ogilvie10} for a 
derivation of the corresponding hydrodynamic model.

Our simulation domain is a
full ball of radius $R$.
The Boussinesq approximation is formally valid
at sufficiently small radii where 
the background thermodynamic profiles vary little across the domain.
For example, appropriate values of $R/R_\star$ 
are $\sim 0.1$ for a polytrope with $n = 3$, $\sim 0.01$ for low-mass red giant cores, and $\sim 0.2$ for neutron stars.

We non-dimensionalize the equations using the ball radius $R$ for the length scale and the \Alfven~crossing time $R/v_A^i$ for the time scale, where $v_A^i = \sqrt{\langle \|\bm{B}(t = 0)\|^2 \rangle_V/4\pi\rho_c}$. The rescaled variables are
\begin{gather}
    r \rightarrow \frac{r}{R},
    \quad
    t \rightarrow \frac{v_A^i\,t}{R},
    \nonumber\\
    P \rightarrow \frac{P}{\rho_c\,(v_A^i)^2},
    \quad
    \bm{v} \rightarrow \frac{\bm{v}}{v_A^i}
    \quad
    \bm{B} \rightarrow \frac{\bm{B}}{v_A^i\,\sqrt{4\pi\rho_c}},
    \quad
    \bm{J} \rightarrow 
    \frac{4\pi R}{c\,v_A^i\,\sqrt{4\pi\rho_c}} \bm{J},
    \quad
    \Theta \rightarrow 
    \frac
    {\Theta}
    {N_0\,v_A^i},
    \nonumber\\
    N_0 \rightarrow 
    \frac{N_0\,R}{v_A^i}\frac{R}{R_\star}
    = \brunt_0,
    \quad
    \eta \rightarrow \frac{\eta}{R\,v_A^i}
    = \frac{1}{Lu_0},
    \quad
    \nu \rightarrow \frac{\nu}{R\,v_A^i}
    = \frac{Pm}{Lu_0},
    \quad
    \kappa \rightarrow \frac{\kappa}{R\,v_A^i}
    = \frac{Pm}{PrLu_0},
\end{gather}
The dimensionless form of Eqs.~\ref{eq:boussinesq_equations} then becomes:
\begin{align}
    \left(\partial_t\, + 
    \bm{v}\cdot\nabla
    \right)\,\bm{v} &= 
    - \nabla P 
    + 
    \bm{J} \times \bm{B} 
    +
    \brunt_0\buoy\bm{r} + 
    Pm\,Lu_0^{-1}\nabla^2\bm{v},\nonumber\\
    \left(\partial_t\, + \bm{v}\cdot\nabla
    \right)\,\buoy &= 
   - \brunt_0\bm{v}\cdot\bm{r}
   +  Pr^{-1}\,Pm\,Lu_0^{-1}
   \nabla^2\buoy,\nonumber\\
   \partial_t\bm{A} &= \bm{v}\times\bm{B} 
   - \nabla\Phi + Lu_0^{-1}\nabla^2\bm{A},\nonumber\\
   \bm{B} &= \curl{\bm{A}},
   \quad
   \bm{J} =
   \curl {\bm{B}},\nonumber\\
   \nabla\cdot\bm{v} &= 
   \nabla\cdot\bm{A} = 0
   \label{eq:boussinesq_rescaled}.
\end{align}

At the domain boundary ($r = 1$),
we impose stress-free and impenetrable 
boundary conditions for the velocity field,
a von-Neumann boundary condition for $\Theta$,
and
perfectly conducting boundary conditions for the vector potential:
\begin{align}
    v_r |_{r = 1} = 
    \partial_r(v_\theta/r) |_{r = 1}
    = \partial_r(v_\phi/r) |_{r = 1} = 0,
    \quad
    \frac{d\Theta}{dr}\bigg\rvert_{r = 1} = 0,
    \label{eq:hydro_bdry_conditions}\\
    \Phi |_{r = 1} = 0,
    \quad 
    \bm{r} \times \bm{A}\rvert_{r = 1} = 0.
    \label{eq:A_bdry_conditions}
\end{align}
Solutions of Eq.~\ref{eq:boussinesq_rescaled}
subject to Eq.~\ref{eq:A_bdry_conditions}
satisfy perfectly conducting boundary conditions for the magnetic field:
\begin{align}
    B_r |_{r = 1} = 0,
    \quad
    \bm{r} \times \bm{J} |_{r = 1} = 0  .
    \label{eq:B_bdry_conditions}
\end{align}

We solve Eqs.~\ref{eq:boussinesq_rescaled}- \ref{eq:A_bdry_conditions} in the \texttt{Ball} basis of \texttt{Dedalus}.  The equations are integrated using a second-order Runge--Kutta timestepper \citep{ascher1997implicit} and nonlinear terms are dealiased using the standard $3/2$ rule.
The numerical resolution of most simulations is $(N_r,N_\theta, N_\phi)=(128,128,256)$. We 
used $Pr = Pm = 1$ in all simulations. 
The values of $\{\brunt_0,Lu_0\}$ in each simulation
can be obtained from the initial values provided in Table~\ref{tab:simulation_parameters}
using Eq.~\ref{eq:lundqusit_N_A_def}.

\section{Spectral representation of magnetic fields in spherical geometry}
\label{app:spectral_decomposition}

\subsection{Toroidal--poloidal decomposition}

Any sufficiently smooth solenoidal field 
defined inside the full-ball admits a toroidal--poloidal representation,
\begin{align}
    \bm{B}
    =
    \nabla\times(T\bm{r})
    +
    \nabla\times\nabla\times(P\bm{r})
    \label{eq:tp_decomposition},
\end{align}
where $T, P$ are scalar potentials.
Expanding the potentials in spherical harmonics $T = \sum_{\ell m}T_{\ell m}(r)\,Y_{lm}$, $P = \sum_{\ell m}P_{\ell m}(r)\,Y_{lm}$ we obtain
\begin{align}
    \bm{B}
    =
    \sum_{\ell m}
    \left[
    - T_{\ell m}(r)\,\bm{\Phi}_{\ell m}
    +
    \frac{\ell(\ell+1)}{r}P_{\ell m}(r)\,\bm{Y}_{\ell m}
    +
    \frac{d}{dr}\!\left(rP_{\ell m}\right)\bm{\Psi}_{\ell m}
    \right],
\label{eq:tp_vsh_expansion}
\end{align}
where
\begin{align}
    \bm{\Phi}_{\ell m}
    =
    \bm{r}\times\nabla Y_{\ell m},
    \qquad
    \bm{\Psi}_{\ell m}
    =
    \nabla Y_{\ell m},
    \qquad
    \bm{Y}_{\ell m}
    =
    \hat{\bm r}Y_{\ell m}.
\end{align}
are the standard vector spherical harmonics.

\subsection{The toroidal--poloidal basis}

Magnetic fields we consider in this work live 
in the Hilbert space $L^2_\Sigma(\Omega)$ 
equipped with the standard Euclidean inner product:
\begin{align}
    {L}^2_\Sigma(\Omega)
    =
    \left\{
    \bm{B}:\Omega\rightarrow\mathbb{R}^3
    \,\middle|\,
    \nabla\cdot\bm{B}=0,\;
    B_r|_{r=R}=0
    \right\},
    \quad
    \langle \bm{B}_1,\bm{B}_2\rangle
    =
    \int_\Omega dV\,
    \bm{B}_1^*\cdot\bm{B}_2 .
    \label{eq:magnetic_hilbert_space}
\end{align}
where 
$\Omega = \{ \bm{r} \in \mathbb{R}^3 \, | \,  \|\bm{r}\| < R \}$ is the ball of radius $R$. To represent 
magnetic fields in this space, we choose a basis
closely related to the eigenbasis
of a curl operator $\mathcal{C}$. The operator is
defined with its domain $\mathcal{D}(\mathcal{C})$ as
\begin{align}
    \mathcal{C}\bm{B}
    =
    \nabla\times\bm{B},
    \quad 
    \mathcal{D}(\mathcal{C})
    =
    \left\{
    \bm{B}\in{L}^2_\Sigma(\Omega)
    \,\middle|\,
    \nabla\times\bm{B}\in{L}^2_\Sigma(\Omega)
    \right\}
    \subsetneq L^2_\Sigma(\Omega).
    \label{eq:curl_realization}
\end{align}
The eigenfunctions of $\mathcal{C}$ form a complete basis of ${L}^2_\Sigma(\Omega)$ \citep{Yoshida&Giga90}. This eigenbasis is preferred, because it diagonalizes both magnetic energy and
helicity, i.e. sum of mode energies/helicities is equal to total energy/helicity. The eigenproblem can be stated as
\begin{align}
\nabla\times\bm{M}^{\pm}_k
=
\pm k\,\bm{M}^{\pm}_k,
\qquad
\bm{M}^{\pm}_k\in\mathcal{D}(\mathcal{C}),
\quad k > 0.
\label{eq:curl_eigenproblem}
\end{align}
because $\mathcal{C}$ changes sign under parity. 
Eq.~\ref{eq:curl_eigenproblem} can be 
solved by choosing a toroidal--poloidal
representation for each $\bm{M}^\pm_{k}$ \citep{Chandrasekhar&Kendall57}. 
The eigenvalues are a discrete set of 
wavenumbers \{$k_{\ell n}$\}, which are zeros
of the regular spherical Bessel functions
$j_{\ell}$
\begin{align}
    j_\ell(k_{\ell n}r)\rvert_{r = 1} = 0, \quad n \in \mathbb{N}.
\end{align}
The eigenfunctions $\{\bm{M}^\pm_{\ell m n}\}$ 
can be expressed as linear combinations
\begin{align}
    \bm{M}^{\pm}_{\ell mn}
    =
    \frac{1}{\sqrt{2}}
    \left(
    \bm{M}^{T}_{\ell mn}
    \pm
    \bm{M}^{P}_{\ell mn}
    \right),
    \label{eq:curl_modes}
\end{align}
of normalized toroidal and poloidal modes
\begin{align}
    \bm{M}^{T}_{\ell mn}
    =
    \frac{
    j_\ell(k_{\ell n}r)\bm{\Phi}_{\ell m}
    }{
    \sqrt{\ell(\ell+1)}
    \,
    \|j_\ell(k_{\ell n}r)\|_r
    },
    \quad
    \bm{M}^{P}_{\ell mn}
    &=
    \frac{1}{k_{\ell n}}
    \nabla\times\bm{M}^{T}_{\ell mn},
    \quad 
    j_\ell(k_{\ell n}R) = 0,
    \quad n \in \mathbb{N}
    \label{eq:curl_tor_pol_eigenmodes},
\end{align}
where we defined the standard radial inner product and the norm 
\begin{align}
\langle f,g\rangle_r
=
\int_0^R r^2\,dr\,f^*(r)g(r),
\qquad
\|f\|_r
=
\sqrt{\langle f,f\rangle_r}
\label{eq:radial_inner_product},
\end{align}
The set $\{\bm{M}^T_{\ell m n}, \bm{M}^P_{\ell m n} \}$ is othornomal, i.e.
\begin{align}
    \int\,dV\,{\bm{M}^T_{\ell m n}}^* \bm{M}^T_{\ell' m' n'} = 
    \int\,dV\,{\bm{M}^P_{\ell m n}}^* \bm{M}^P_{\ell' m' n'}
    = 
    \delta_{\ell \ell'}
    \delta_{m m'}
    \delta_{n n'},
    \quad
    \int\,dV\,{\bm{M}^T_{\ell m n}}^*
    \bm{M}^P_{\ell' m' n'} = 0,
\end{align}
and satisfies the identities
\begin{align}
    \nabla \times \bm{M}^T_{\ell m n} = 
    k_{\ell n} \bm{M}^P_{\ell m n},
    \quad
    \nabla \times \bm{M}^P_{\ell m n}
    = k_{\ell n}\,\bm{M}^T_{\ell m n}.
    \label{eq:tor_pol_curl_identities}
\end{align}
By completeness of $\{\bm{M}^\pm_{\ell m n}\}$,
$\{\bm{M}^T_{\ell m n}, \bm{M}^P_{\ell m n}\}$
is also complete in $L^2_\Sigma$. We use
the latter as our basis, because it allows control
over the poloidal component, whose evolution
is restricted in strongly stratified 
relaxation (Sec.~\ref{sec:stratification_constraint}).

Fixing the Coulomb gauge $\nabla\cdot\bm{A} = 0$,
and using Eq.~\ref{eq:tor_pol_curl_identities}, a complete representation of the magnetic field $\bm{B}$ and the vector potential $\bm{A}$ can be
written as
\begin{align}
    \bm{B}
    =
    \sum_{\ell mn}
    \left(
    B^T_{\ell mn}\bm{M}^T_{\ell mn}
    +
    B^P_{\ell mn}\bm{M}^P_{\ell mn}
    \right),
    \quad
    \bm{A}
    =
    \sum_{\ell mn}
    k_{\ell n}^{-1}
    \left(
    B^P_{\ell mn}\bm{M}^T_{\ell mn}
    +
    B^T_{\ell mn}\bm{M}^P_{\ell mn}
    \right)
    \label{eq:curl_expansion},
\end{align}
with complex coefficients $\{B^T_{\ell m n}, B^P_{\ell m n}\}$, which we call the \emph{toroidal--poloidal representation} of the field. Magnetic energy and helicity are
\begin{align}
    E
    &=
    \frac{1}{8\pi}\int_\Omega dV\,|\bm{B}|^2
    =
    \sum_{\ell mn}E_{\ell mn}
    =
    \frac{1}{8\pi}
    \sum_{\ell mn}
    \left(
    |B^T_{\ell mn}|^2
    +
    |B^P_{\ell mn}|^2
    \right),
    \label{eq:curl_energy}
    \\
    H
    &=
    \int_\Omega dV\,\bm{A}\cdot\bm{B}
    =
    \sum_{\ell mn}H_{\ell mn}
    =
    \sum_{\ell mn}
    \left(
        2\,k_{\ell n}^{-1}|B^T_{\ell m n}||B^P_{\ell m n}|
        \cos\Delta\phi_{\ell m n}
    \right)
    \label{eq:curl_helicity},
\end{align}
where $\Delta\phi_{\ell m n}$
denotes the complex phase difference between $B^T_{\ell m n}, B^P_{\ell m n}$. Note that each mode satisfies the realizibility bound
\begin{align}
    H_{\ell mn}
    =
    2k_{\ell n}^{-1}
    |B^T_{\ell mn}|
    |B^P_{\ell mn}|
    \cos\Delta\varphi_{\ell mn} 
    \leq 16\pi\,k_{\ell n}^{-1}
    \sqrt{E^T_{\ell m n}E^P_{\ell m n}}
    \label{eq:tp_helicity},
\end{align}
with $E^{T,P}_{\ell m n} = 
{|B^{T,P}_{\ell m n}|}^2/8\pi$. This motivates defining the modal \emph{toroidal--poloidal coupling parameter} as
\begin{align}
    s_{{\rm TP},\ell mn}
    =
    \frac{
    H_{\ell mn}
    }{
    16\pi\sqrt{
    E^T_{\ell mn}E^P_{\ell mn}
    }
    k_{\ell n}^{-1}
    }
    =
    \cos\Delta\varphi_{\ell mn}
    \label{eq:modal_stp},
\end{align}
with $s_{TP, \ell m n} = 0$ whenever 
$E^{T}_{\ell m n} = 0$ or $E^{P}_{\ell m n} = 0$,
and $s_{TP, \ell m n} = \pm 1$ if and only if 
$\Delta\phi_{\ell m n} \in \{0, \pi\}$. 
The corresponding global quantity is defined as
\begin{align}
    s_{TP}
    =
    \frac{
    \left|
    \sum_{\ell mn}
    H_{\ell mn}
    \right|
    }{
    \sum_{\ell mn}
    16\pi\sqrt{
    E^T_{\ell mn}E^P_{\ell mn}
    }
    k_{\ell n}^{-1}
    }.
    \label{eq:global_stp}
\end{align}
The parameter $s_{TP, \ell m n}$ isolates the phase coupling between toroidal and poloidal components from their relative amplitudes, while $s_{TP}$ is a convenient global measure of this coupling, weighted by
the magnetic energy.

\begin{deluxetable}{c|ccccccc|ccccccc}
\tabletypesize{\scriptsize}

\tablecaption{Initial and final properties of the simulation suite.
Final quantities are evaluated using the equilibrium-time criterion
$t_E/t_H=0.6$.
\label{tab:simulation_parameters}}

\tablehead{
\multicolumn{15}{c}{} \\
\multicolumn{1}{c}{} &
\multicolumn{7}{c}{Initial state} &
\multicolumn{7}{c}{Final state} \\
\colhead{Simulation} &
\colhead{$s_{TP}^i$} &
\colhead{$k_H^i R/\pi$} &
\colhead{$\ell_H^i$} &
\colhead{$(E_T/E_P)^i$} &
\colhead{$(E_r/E_P)^i$} &
\colhead{$\brunt^i$} &
\colhead{$\lundquist^i$} &
\colhead{$s_{TP}^f$} &
\colhead{$k_H^f R/\pi$} &
\colhead{$\ell_H^f$} &
\colhead{$(E_T/E_P)^f$} &
\colhead{$(E_r/E_P)^f$} &
\colhead{$\brunt^f$} &
\colhead{$\lundquist^f$}
}
\startdata
\texttt{HELICAL} %
& 1.00 & 13.35 & 18.15 & 1.000 & 0.650 & 7.25 & 1318 %
& 0.98 & 2.93 & 4.31 & 0.513 & 0.617 & 87.6 & 2261 \\
\hline
\multicolumn{15}{c}{Varying $s_{TP}^i$} \\
\hline
\texttt{SUBHELICAL} %
& 0.01 & 13.39 & 18.46 & 0.974 & 0.648 & 7.22 & 1314 %
& 0.80 & 2.23 & 2.83 & 0.716 & 0.601 & 2480 & 138 \\
\texttt{phase\_04\_2} %
& 0.11 & 13.39 & 18.46 & 0.974 & 0.649 & 7.22 & 1314 %
& 0.98 & 3.21 & 5.04 & 0.420 & 0.714 & 310 & 535 \\
\texttt{phase\_06} %
& 0.03 & 13.40 & 18.46 & 0.974 & 0.647 & 7.22 & 1313 %
& 0.96 & 2.90 & 4.15 & 0.482 & 0.680 & 827 & 244 \\
\texttt{phase\_05} %
& 0.34 & 13.38 & 18.43 & 0.976 & 0.644 & 7.23 & 1315 %
& 0.98 & 3.19 & 4.85 & 0.457 & 0.668 & 163 & 1026 \\
\hline
\multicolumn{15}{c}{Varying $E_T^i/E_P^i$} \\
\hline
\texttt{POLOIDAL} %
& 1.00 & 14.42 & 18.15 & 0.010 & 0.649 & 6.71 & 1220 %
& 0.97 & 6.52 & 12.15 & 0.125 & 0.902 & 66.1 & 605 \\
\texttt{pol\_tor\_02\_unstr} %
& 1.00 & 14.42 & 18.15 & 0.010 & 0.649 & 0 & 1220 %
& 1.00 & 1.29 & 1.05 & 0.868 & 0.387 & 0 & 1648 \\
\texttt{pol\_tor\_01} %
& 1.00 & 14.23 & 18.15 & 0.100 & 0.646 & 6.80 & 1236 %
& 0.98 & 4.23 & 7.24 & 0.221 & 0.808 & 79.2 & 1201 \\
\texttt{pol\_tor\_01\_unstr} %
& 1.00 & 14.23 & 18.15 & 0.100 & 0.646 & 0 & 1236 %
& 1.00 & 1.30 & 1.05 & 0.851 & 0.387 & 0 & 3070 \\
\texttt{pol\_tor\_04} %
& 1.00 & 12.57 & 18.15 & 10.0 & 0.647 & 7.70 & 1400 %
& 0.98 & 1.48 & 1.30 & 0.830 & 0.251 & 320 & 2412 \\
\texttt{pol\_tor\_04\_unstr} %
& 1.00 & 12.57 & 18.15 & 10.0 & 0.647 & 0 & 1400 %
& 1.00 & 1.35 & 1.11 & 0.904 & 0.404 & 0 & 3019 \\
\texttt{TOROIDAL} %
& 1.00 & 12.43 & 18.15 & 100 & 0.643 & 7.78 & 1415 %
& 0.98 & 1.19 & 1.05 & 2.20 & 0.142 & 714 & 1687 \\
\texttt{pol\_tor\_05\_unstr} %
& 1.00 & 12.43 & 18.15 & 100 & 0.643 & 0 & 1415 %
& 1.00 & 1.35 & 1.10 & 0.723 & 0.390 & 0 & 1685 \\
\texttt{large\_02\_2} %
& 0.99 & 2.99 & 4.03 & 1000 & 0.590 & 8.10 & 5894 %
& 0.99 & 1.09 & 1.05 & 18.6 & 0.177 & 85.7 & 4147 \\
\texttt{large\_02\_unstr} %
& 0.99 & 2.99 & 4.03 & 1000 & 0.590 & 0 & 5894 %
& 1.00 & 1.27 & 1.04 & 0.897 & 0.385 & 0 & 2065 \\
\texttt{large\_03} %
& 1.00 & 3.67 & 4.03 & 0.001 & 0.578 & 6.59 & 4793 %
& 0.79 & 3.39 & 4.71 & 0.270 & 0.773 & 30.1 & 1227 \\
\texttt{large\_03\_unstr} %
& 1.00 & 3.67 & 4.03 & 0.001 & 0.578 & 0 & 4793 %
& 1.00 & 1.33 & 1.08 & 0.805 & 0.390 & 0 & 2009 \\
\hline
\multicolumn{15}{c}{Varying $\brunt^i$} \\
\hline
\texttt{UNSTRATIFIED} %
& 1.00 & 13.35 & 18.15 & 1.000 & 0.650 & 0 & 1318 %
& 1.00 & 1.25 & 1.02 & 0.954 & 0.387 & 0 & 4224 \\
\texttt{brunt\_02} %
& 1.00 & 13.35 & 18.15 & 1.000 & 0.650 & 0.000725 & 1318 %
& 1.00 & 1.25 & 1.02 & 0.911 & 0.382 & 0.0259 & 4220 \\
\texttt{brunt\_04} %
& 1.00 & 13.35 & 18.15 & 1.000 & 0.650 & 0.0725 & 1318 %
& 0.99 & 2.08 & 2.64 & 0.652 & 0.487 & 1.22 & 3227 \\
\texttt{brunt\_05} %
& 1.00 & 13.35 & 18.15 & 1.000 & 0.650 & 0.725 & 1318 %
& 0.98 & 2.49 & 3.48 & 0.531 & 0.553 & 10.1 & 2721 \\
\texttt{brunt\_06} %
& 1.00 & 13.55 & 17.80 & 1.000 & 0.653 & 81.4 & 1128 %
& 0.98 & 3.18 & 4.72 & 0.497 & 0.635 & 907 & 1838 \\
\hline
\multicolumn{15}{c}{Varying $E_r^i/E_P^i$} \\
\hline
\texttt{ISOTROPIC} %
& 1.00 & 12.64 & 2.50 & 1.000 & 0.143 & 7.65 & 1392 %
& 0.98 & 1.60 & 1.03 & 3.67 & 0.491 & 150 & 4436 \\
\texttt{aniso\_03} %
& 1.00 & 13.02 & 8.39 & 1.000 & 0.335 & 7.43 & 1352 %
& 0.95 & 1.58 & 1.20 & 0.683 & 0.516 & 205 & 3331 \\
\texttt{ANISOTROPIC} %
& 1.00 & 15.50 & 21.33 & 1.000 & 0.652 & 6.24 & 1135 %
& 0.98 & 2.94 & 4.16 & 0.454 & 0.628 & 97.9 & 2011 \\
\hline
\multicolumn{15}{c}{Shell configurations} \\
\hline
\texttt{POLOIDAL\_SHELL} %
& 1.00 & 9.99 & 15.01 & 1.000 & 0.937 & 19.4 & 1761 %
& 0.99 & 5.37 & 7.02 & 0.303 & 0.762 & 46.0 & 2569 \\
\texttt{TOROIDAL\_SHELL} %
& 1.00 & 3.92 & 4.67 & 90000 & 0.720 & 58.7 & 4484 %
& 1.00 & 1.71 & 1.02 & 1085 & 0.113 & 574 & 2412 \\
\hline
\multicolumn{15}{c}{Varying $k_H^i$} \\
\hline
\texttt{ell\_02\_2} %
& 1.00 & 6.64 & 8.68 & 1.000 & 0.621 & 7.28 & 1324 %
& 0.98 & 2.49 & 3.28 & 0.616 & 0.537 & 38.2 & 1794 \\
\texttt{ell\_01\_2} %
& 1.00 & 26.91 & 37.29 & 1.000 & 0.658 & 7.19 & 1308 %
& 0.98 & 3.14 & 5.03 & 0.402 & 0.674 & 229 & 3026 \\
\hline
\multicolumn{15}{c}{Varying $\lundquist^i$} \\
\hline
\texttt{lu\_00\_2} %
& 1.00 & 13.35 & 18.15 & 1.000 & 0.650 & 7.25 & 659 %
& 0.98 & 2.79 & 4.03 & 0.487 & 0.608 & 103 & 1061 \\
\texttt{lu\_01\_2\_hi} %
& 1.00 & 13.35 & 18.15 & 1.000 & 0.650 & 7.25 & 2636 %
& 0.98 & 2.65 & 3.80 & 0.510 & 0.609 & 105 & 4639 \\
\enddata
\end{deluxetable}

\begin{figure*}
    \centering
    \includegraphics[width= \textwidth]{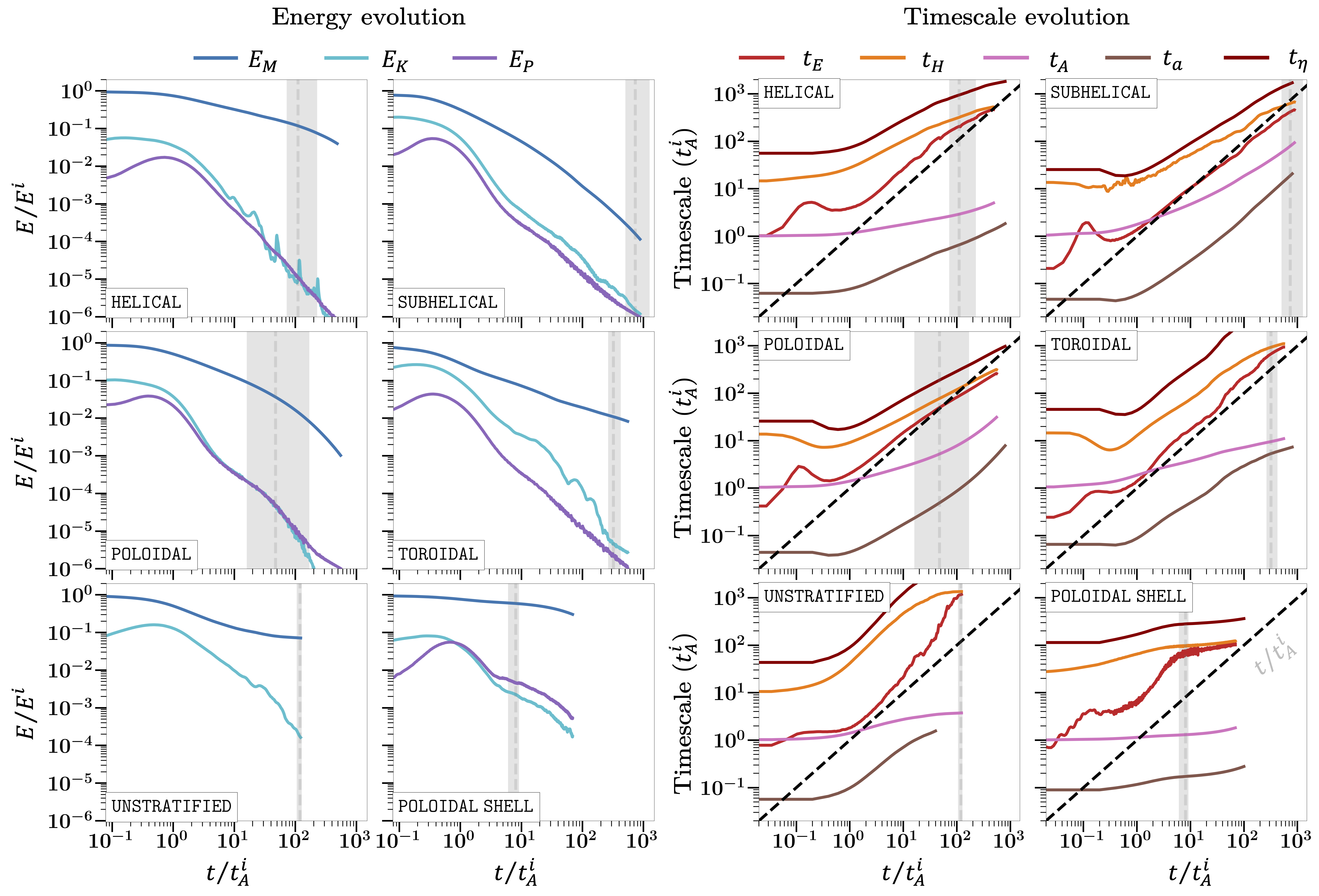}
    \caption{
    Left:
    Evolution of magnetic ($E_M$), kinetic ($E_K$) and potential ($E_P$) energy in representative simulations. 
    Right:
    Instantaneous timescales of 
    energy decay $t_E$ and
    helicity decay $t_H$,
    alongside the
    global \Alfven-timescale $t_A$,
    local \Alfven-timescale $t_a$,
    and local Ohmic timescale $t_\eta$ (see Eq.~\ref{eq:inst_timescales} for definitions). 
    The simulation $t$
    is 
    shown
     by the black  
    dashed lines for reference. 
    In all simulations, 
    energy decays faster than helicity
    at early times
    $(t_E/t_H \lesssim 0.1)$.
    As the 
    evolution transitions toward resistive
    decay of a stable equilibrium,
    $t_E$ gradually increases and approaches $t_H.$
    We identify the onset of equilibrium by
    the time window where $t_E/t_H \in [0.5, 0.7]$,
    marked by the shaded gray regions.
    Table~\ref{tab:simulation_parameters} reports final equilibrium values measured when $t_E/t_H =
    0.6$, which is marked with vertical dashed lines.
    }
    \label{fig:appendix_budget}
\end{figure*}

\section{Initial conditions}
\label{app:initial_conditions}

For the ball-filling fields of Sec.~\ref{sec:cores}, we specify
a spectral shape
\begin{align}
    \mathcal{E}_{ball}(k) = \left(\frac{k}{k_0}\right)^{q}
    \exp{1 -(k/k_0)^2}
    \label{eq:energy_spectrum_core}.
\end{align}
The free parameters 
$\{k_0, q\}$ together determine $k_H^i$. We set $q = 7$ in all simulations, similar to \cite{Hosking&Schekochihin21}, and we set
$k_0 = 12\,\pi/R$ in most simulations, except for those that vary $k_H^i$ and $Lu_H^i$. The remaining control parameters of the initial fields are 
$\mathcal{R} := E^i_T/E^i_P$ and $s^i_{TP}$. 
The complex coefficients in Eq.~\ref{eq:curl_expansion} 
are then initialized as:
\begin{align}
    B^P_{\ell mn} = 
    \frac{\sqrt{8\pi E^i}}{\sqrt{1 + \mathcal{R}}}
    \sqrt{
    \frac{\mathcal{E}_{ball}(k_{\ell n})}
    {\sum_{\ell'm'n'}\,
    \mathcal{E}_{ball}(k_{\ell'n'})}
    }
    e^{i\phi^p_{\ell mn}},
    \quad
    B^T_{\ell mn} =  
    \sqrt{\mathcal{R}}
    B^P_{\ell mn}\,e^{\pm i\,\arccos{(s^i_{TP})}}
    \label{eq:core_initial_states}.
\end{align}
Here, $E^i$ is the initial total magnetic energy, and $\phi^p_{\ell mn}$ are phases. The phases $\phi^p_{\ell m n}$ and the sign of the relative phase $\pm \arccos(s^i_{TP})$ are chosen randomly. Because $\bm{B}$ is real,
the phases must satisfy
$\phi^{p}_{\ell(-m)n} = - \phi^{p}_{\ell m n}$
for $|m| \geq 1$ and $\phi^{p}_{\ell m n} \in \{0, \pi\}$ 
for $m=0$.  The latter restricts the axisymmetric modes to
$s_{TP, \ell mn} \in \{0, \pm 1\}$,
so we set 
$B^P_{\ell 0n} = B^T_{\ell 0n} = 0$ in the initial conditions. 
Therefore,
phases are chosen only for
modes $1 \leq m \leq \ell$, and the reality condition then sets the modes with $m<0$. We also ran simulations where the $m=0$ 
modes are initialized with $s_{TP, \ell 0 n} = \pm 1$. 
This did not change the outcome 
because these modes carry a negligible fraction of the initial energy.
 
In the shell simulations of Sec.~\ref{sec:shells}, we instead 
control the initial angular spectrum $E(\ell)$ (Eq.~\ref{eq:spectra_def}):
\begin{align}
    \mathcal{E}_{shell}(\ell) = 
    \left(\frac{L(\ell)}{L_0}\right)^{q}
    \exp{(1 -(L(\ell)/L_{0})^2)},
    \quad L(\ell) := \sqrt{\ell(\ell + 1)},
    \label{eq:energy_spectrum_shell}
\end{align}
with constants $\{L_0, q\}$ and $q = 7$. At each $(\ell,m)$, the amplitudes are weighted by their projections onto a chosen radial profile $f(r)$. We used
\begin{align}
    f(r) := \frac{r^{p_1}\,(1 - r)^{p_2}}{\norm{f}_r},
\end{align}
with $p_1 = p_2 = 15$ in all shell simulations. 
This gives a relatively thin shell centered at half-radius $r = 0.5$ of the computational domain. The coefficients are then initialized with
\begin{align}
    B^P_{\ell mn} = 
    \frac{\sqrt{8\pi E^i}}{\sqrt{1 + \mathcal{R}}}
    \sqrt{
    \frac{\mathcal{E}_{shell}(\ell)}
    {\sum_{\ell'm'}\,
    \mathcal{E}_{shell}(\ell)}
    }
    e^{i\phi^p_{\ell m}}\,
    \frac{\langle j_l(k_{\ell n}r), f(r) \rangle_r}
    {\sqrt{
    \sum_{n^\prime}\,
    |\langle j_l(k_{\ell n^\prime}r), f(r) \rangle_r|^2}
    },
    \quad
    B^T_{\ell m n} = 
    \sqrt{\mathcal{R}}
    B^P_{\ell m n}
    e^{\pm i \arccos(s^i_{TP})}
    \label{eq:shell_initial_states}.
\end{align}

\section{Initializing and analyzing the simulations}

Initializing and analyzing simulations in \texttt{Dedalus} requires 
additional steps for two reasons:  (i) for a 
given $\bm{B}$, the vector potential in Eq.~\ref{eq:curl_expansion} generally differs from the simulation vector potential by a gauge transformation, since the latter satisfies the boundary condition in Eq.~\ref{eq:A_bdry_conditions}, and (ii) \texttt{Dedalus} represents
the fields in a Zernike basis \citep{Vasil+19}, so a mapping
between toroidal--poloidal and Zernike representations
is needed. 

We use an intermediate Laplacian eigenbasis that incorporates the boundary condition in Eq.~\ref{eq:A_bdry_conditions} to transform between the simulation vector potential $\bm{\tilde{A}}$ evolved in Dedalus and the toroidal-poloidal representation in Eq.~\ref{eq:curl_expansion} used for initializing and analyzing 
the magnetic fields. One can define the Laplacian operator $\mathcal{L}_B$ with its domain:
\begin{align}
    \mathcal{L}_B\bm{B} = \nabla^2\,\bm{B},
    \quad 
    \mathcal{D}(\mathcal{L}_B) = 
    \{ \bm{B} \in L^2_\Sigma(\Omega) \,\,|\,\,
    \bm{r} \times (\nabla \times \bm{B})\rvert_{r = R} = 0
    \}.
\end{align}
Similar to $\mathcal{C}$, this operator has an orthonormal eigenbasis complete in $L^2_\Sigma(\Omega)$ with toroidal and poloidal eigenfunctions
\begin{align}
    \bm{\tilde{M}}^{T}_{\ell mn}
    =
    \frac{
    j_\ell(k^t_{\ell n}r)\bm{\Phi}_{\ell m}
    }{
    \sqrt{\ell(\ell+1)}
    \,
    \|j_\ell(k^t_{\ell n}r)\|_r
    },
    \quad
    \bm{\tilde{M}}^{P}_{\ell mn}
    &=
    \frac{
    \nabla\times (j_\ell(k^p_{\ell n}r)\bm{\Phi}_{\ell m})
    }{
    k^p_{\ell n}\,\sqrt{\ell(\ell+1)}
    \,
    \|j_\ell(k^p_{\ell n}r)\|_r
    },
    \quad n \in \mathbb{N}
\end{align}
and wavenumbers $\{k^t_{\ell n}, k^p_{\ell n}\}$ given by
\begin{align}
    j_{\ell}(k^p_{\ell n}R) = 
    \frac{d}{dr}(r\,j_{\ell}(k^t_{\ell n}r))\rvert_{r = R} = 0 .  
\end{align}
The field and the vector potential can be represented in this basis
\begin{align}
    \bm{B} = \sum_{\ell m n}\,
    \tilde{B}^T_{\ell m n}\,\bm{\tilde{M}}^T_{\ell m n}
    + 
    \tilde{B}^P_{\ell m n}\,\bm{\tilde{M}}^P_{\ell m n},
    \quad
    \bm{A} = \sum_{\ell m n}\,
    \tilde{B}^P_{\ell m n}\,\bm{\tilde{A}}^T_{\ell m n}
    + 
    \tilde{B}^T_{\ell m n}\,\bm{\tilde{A}}^P_{\ell m n},
    \label{eq:laplacian_representation}
\end{align}
with the boundary-compatible vector potential basis
\begin{align}
    \bm{\tilde{A}}^{T}_{\ell mn}
    =
    \frac{
    j_\ell(k^p_{\ell n}r)\bm{\Phi}_{\ell m}
    }{
    k^p_{\ell n}\,
    \sqrt{\ell(\ell+1)}
    \,
    \|j_\ell(k^p_{\ell n}r)\|_r
    },
    \quad
    \bm{\tilde{A}}^{P}_{\ell mn}
    &=
    \frac{
    \nabla\times (j_\ell(k^t_{\ell n}r)\bm{\Phi}_{\ell m})
    }{
    {k^t_{\ell n}}^2\,\sqrt{\ell(\ell+1)}
    \,
    \|j_\ell(k^t_{\ell n}r)\|_r
    },
    \quad n \in \mathbb{N}.
\end{align}
Eq.~\ref{eq:laplacian_representation} allows extracting the 
coefficients $\{\tilde{B}^T_{\ell m n}, \tilde{B}^P_{\ell m n}\}$
from \texttt{VectorField} objects $\bm{A}$ and $\bm{B}$ on \texttt{Dedalus}. We define the \texttt{Field} objects
\begin{align}
    r\,A_r = \bm{r}\cdot\,\bm{A}, 
    \quad
    r\,B_r = \bm{r}\cdot\,\bm{B}.
\end{align}
Their Zernike coefficients $a_{\ell m n}$ and $b_{\ell m n}$
are directly available from the coefficient-space representation
in \texttt{Dedalus}.
They are related to Eq.~\ref{eq:laplacian_representation} via 
\begin{align}
     r\, A_r &= 
    \sum_{\ell m n} a_{\ell mn} 
    \frac{Z^{\ell}_{n}Y_{\ell m}}{\|Z^{(\ell)}_{n}\|_r}
    = -\sum_{\ell m n} \ell(\ell + 1)\,
    \tilde{B}^T_{\ell m n}
    \frac{j_{\ell}(k^t_{\ell n}\,r)
    Y_{\ell m}}
    {{k^t_{\ell n}}^2
    \sqrt{\ell(\ell+1)}
    \,
    \|j_\ell(k^t_{\ell n}r)\|_r},
    \nonumber\\
    r\,B_r &= \sum_{\ell m n} 
    b_{\ell mn}
    \frac{Z^{\ell}_n Y_{\ell m}}{\|Z^{(\ell)}_{n}\|_r}= 
    -\sum_{\ell m n} \ell(\ell + 1)\,
    \tilde{B}^P_{\ell m n}
    \frac{j_{\ell}(k^p_{\ell n}\,r)Y_{\ell m}}
    {k^p_{\ell n}
    \sqrt{\ell(\ell+1)}
    \,
    \|j_\ell(k^p_{\ell n}r)\|_r},
\end{align}
where radial functions $Z^{(\ell)}_n(r)$
are Jacobi polynomials \citep{Vasil+19}. 
We then obtain the transformation
\begin{align}
    \tilde{B}^T_{\ell m n} = 
    -\sum_{n^\prime}
    \frac{{k^t_{\ell n}}^2}
    {\sqrt{\ell(\ell + 1)}}
    \mathcal{Z}^{(\ell), T\leftarrow Z}_{n n^\prime} 
    a_{\ell m n^\prime}
    ,\quad
    \tilde{B}^P_{\ell m n} = 
    -\sum_{n^\prime}
    \frac{{k^p_{\ell n}}}
    {\sqrt{\ell(\ell + 1)}}
    \mathcal{Z}^{(\ell), P\leftarrow Z}_{n n^\prime} 
    b_{\ell m n^\prime},
\end{align}
with projection matrices
\begin{align}
    \mathcal{Z}^{(\ell), T, P \leftarrow Z}_{nn'}
    = 
    \frac{\langle j_\ell(k^{t, p}_{\ell n}r),
    Z^{(\ell)}_{n^\prime}
    \rangle_r}
    {
    \|j_\ell(k^{t, p}_{\ell n}r)\|_r
    \|Z^{(\ell)}_{n'}\|_r}.
\end{align}
The final mapping to the toroidal--poloidal representation of Eq.~\ref{eq:curl_expansion} is given by
\begin{align}
    B^{P}_{\ell m n} = \tilde{B}^P_{\ell m n},
    \quad 
    B^T_{\ell m n} = 
    \sum_{n'}\,D^{(\ell)}_{nn'}\,\tilde{B}^T_{\ell m n'},
\end{align}
with projection matrices
\begin{align}
    D^{(\ell)}_{nn'}
    = 
    \frac{
    \langle j_\ell(k^p_{\ell n}r),
    j_\ell(k^t_{\ell n'}r)
    \rangle_r}
    {
    \|j_\ell(k^p_{\ell n}r)\|_r
    \|j_\ell(k^t_{\ell n'}r)\|_r,
    }
\end{align}
which also map $\tilde{B}^{T}_{\ell m n} = \sum_{n'}\,D^{(l)}_{n'n}\,B^T_{\ell m n'}$.

We initialize simulations with $\{\tilde{B}^T_{\ell m n}, \tilde{B}^P_{\ell m n}\}$ corresponding to a target representation
given by Eq~\ref{eq:core_initial_states} or Eq.~\ref{eq:shell_initial_states}. The truncation error between the target coefficients $\{B^T_{\ell m n}, B^P_{\ell m n}\}$ and those
 realized by $\{\tilde{B}^T_{\ell m n}, \tilde{B^P_{\ell m n}}\}$ is primarily limited by the simulation resolution. For our base resolution 
$(N_\phi, N_\theta, N_r) = (256, 128, 128)$, we truncated the 
target toroidal--poloidal representation (Eq.~\ref{eq:curl_expansion})
at $64$ spherical harmonics and $64$ Bessel modes. We found that 
the initial conditions are fairly well-represented in the simulation (Fig.~\ref{fig:streamlines_landscape}). When analyzing simulation
outputs, we are limited by the number of modes included in 
Eq.~\ref{eq:curl_expansion}. We used $256$ spherical harmonics and
$512$ radial Bessel modes to represent simulation data. To monitor
accuracy, we compared the total energy computed by \texttt{Dedalus}
to energy obtained from summing the spectrum $\sum_{\ell m n}\,E_{\ell m n}$ and found that the two agreed within $\sim 10^{-4}$ relative error throughout all simulations. The projection matrices 
$\mathcal{D}^{(\ell)}_{nn'}$ are computed analytically, while the
matrices $\mathcal{Z}^{(\ell), T, P \leftarrow Z}_{nn'}$ are computed using a Gauss-Legendre quadrature of order $1024$, which converged to machine precision.

\section{Simulation suite and the energy evolution}
\label{app:simulation_suite}

The ideal limit of  
the Boussinesq system in Eq.~\ref{eq:boussinesq_rescaled}
($\nu = \kappa = \eta = 0$)
conserves the total energy 
$E_{tot} = E_M + E_K + E_P$, where $E_M$ is the magnetic energy,
$E_K$ is the kinetic energy, and $E_P$ is the potential energy:
\begin{align}
    E_M = 
    \frac{1}{2}\int\,dV\,B^2,
    \quad
    E_K = 
    \frac{1}{2}\int\,dV\,v^2,
    \quad
    E_P = 
    \frac{1}{2}\int\,dV\,\Theta^2.
\end{align}
In the left panel of Fig.~\ref{fig:appendix_budget}, we show the time evolution of these quantities in representative simulations. In all simulations, the kinetic and potential energy reach their peak values within a few $t_A^i$. Later on, kinetic energy decays faster than the magnetic energy, indicating evolution towards a stable magnetic equilibrium.

The right panel of Fig.~\ref{fig:appendix_budget}
shows the evolution of instantaneous timescales measured from the simulation output,
\begin{align}
\label{eq:inst_timescales}
    t_E(t) = \frac{E_M(t)}{|\dot{E}_M(t)|},
    \quad
    t_H(t) = \frac{|H(t)|}{|\dot{H}(t)|},
    \quad
    t_A(t) = \frac{R}{v_A(t)},\quad
    t_a(t) = \frac{\pi/2}{k_H(t)\,v_A(t)},\quad
    t_\eta(t) = \frac{\lundquist_0}{(k_H(t)\,R)^{2}},
\end{align}
which are, respectively, the magnetic energy decay timescale, helicity decay timescale, global and local \Alfven\,timescales, and the local Ohmic timescale. 

In all simulations, helicity decays 
approximately on the Ohmic timescale $t_H \sim t_{\eta}$. In \texttt{HELICAL}, magnetic energy initially decays on the intermediate timescale $t_E \sim \sqrt{t_\eta\,t_a} \lesssim 0.1\,t_H$, consistent with reconnection-controlled decay
in the Sweet-Parker regime
\citep{Hosking&Schekochihin21}. In the other simulations, 
energy decays faster. As the relaxation proceeds, $t_E$ 
increases and gradually approaches $t_H \sim t_\eta$ in all simulations, which indicates a transition to a stable, static equilibrium that then decays on Ohmic timescales. 
In each subplot, the vertical dashed line marks the 
time when $t_E/t_H$ reaches $0.6$.
This snapshot is identified as the equilibrium, and
its properties are reported in Table~\ref{tab:simulation_parameters}.
To estimate the uncertainty, we also marked the time interval 
between $t_E/t_H = 0.5$ and $t_E/t_H = 0.7$.
The state parameters at these times are shown
as the error bars in Figs.~\ref{fig:brunt_scan} and 
\ref{fig:s_TP_scan}.

\newpage

\section{Relaxation of predominantly
horizontal poloidal fields}
\label{app:further_scans}

\begin{figure*}
    \centering
    \includegraphics[width=\textwidth]{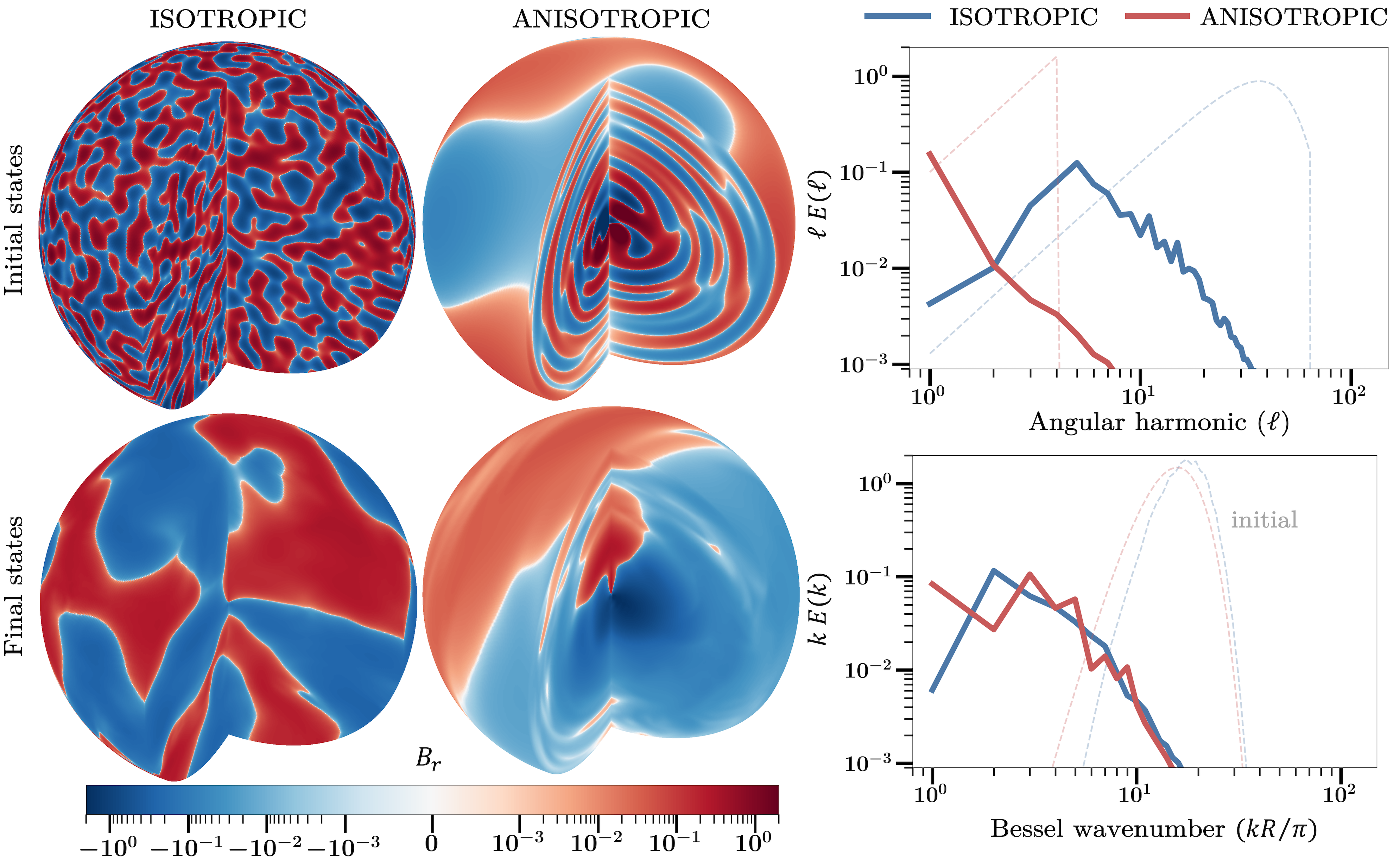}
    \caption{
    Comparing the relaxation of an isotropic ($E_r^i/E_P^i\sim 0.7$, \texttt{ISOTROPIC}) and anisotropic ($E_r^i/E_P^i \approx 0.1$, \texttt{ANISOTROPIC}) initial magnetic field. 
    Both have an initial Bessel spectrum similar to \texttt{HELICAL} and $E_T^i/E_P^i \approx 1$. In \texttt{ANISOTROPIC}, only modes $\ell \leq 4$ are initialized and fields are predominantly horizontal $B_\theta,B_\phi\gg B_r$.
    Left: The radial component $B_r$ of the initial states (top row) and  final equilibrium states (bottom row). Right: Angular spectra  $E(\ell)$ (top panel) and Bessel spectra $E(k)$ (bottom panel). \texttt{ISOTROPIC} evolves nearly identical to \texttt{HELICAL}: the radial fields can resist the horizontal motions needed for the inverse cascade, resulting in a small-scale equilibrium with $\ell_H^f\sim4$. In \texttt{ANISOTROPIC}, the radial fields are too weak to resist and the inverse cascade can continue to the global scale, resulting in a final twisted torus state with $\ell_H^f \approx 1$,
    and significantly more energy 
    at $k \approx \pi/R$.
    }
    \label{fig:aniso_scan}
\end{figure*}

In Fig.~\ref{fig:aniso_scan}, we explore the role of the anisotropy parameter $E_r/E_P$ by initializing a simulation with $E_r^i/E_P^i\sim0.1$ (\texttt{ANISOTROPIC}) and comparing it against a simulation with $E_r^i/E_P^i\sim0.7$ (\texttt{ISOTROPIC}, which is nearly identical to \texttt{HELICAL}). Both initial states have $s_{TP}^i\sim1$, $E_T^i/E_P^i\approx1$, and the same  energy spectrum $E(k)$, but \texttt{ANISOTROPIC} has only modes with $\ell \leq 4$. We find that the tails of two energy spectra $E(k)$ of the final equilibria are similar, but substantially more energy is transferred to the largest scale $kR/\pi \approx 1$ in \texttt{ANISOTROPIC}. This indicates that the horizontal dynamics can transfer energy to large scales more efficiently when $B_r$ is weak. The final equilibrium in \texttt{ANISOTROPIC} is a twisted torus ($\ell_H^f \approx 1$),  similar to \texttt{TOROIDAL} in Fig.~\ref{fig:streamlines_landscape}.


\newpage

\bibliographystyle{aasjournal}
\bibliography{refs}

\end{CJK*}

\end{document}